\documentclass[reprint,frontmatterverbose,preprintnumbers,nofootinbib,nobibnotes,amsmath,amssymb,aps,pra,floatfix,superscriptaddress]{revtex4-2}

\usepackage[colorlinks=true,linkcolor=blue,urlcolor=blue,citecolor=blue,anchorcolor=blue]{hyperref}
\usepackage{physics,xurl,placeins,graphicx,dcolumn,bm}
\usepackage[mathlines]{lineno}
\usepackage{capt-of,microtype,booktabs,siunitx}

\AtBeginDocument{%
  \fontsize{10pt}{12pt}\selectfont
  \addtolength{\textheight}{1cm}
  \setlength{\abovedisplayskip}{1.5pt}
  \setlength{\belowdisplayskip}{2pt}
  \setlength{\abovedisplayshortskip}{2pt}
  \setlength{\belowdisplayshortskip}{2pt}
}

\makeatletter
\renewcommand{\frontmatter@abstractwidth}{480pt}
\makeatother

\newcommand{\spare}{\mathopen{\scalebox{0.85}{$($}}}
\newcommand{\spareclose}{\mathclose{\scalebox{0.85}{$)$}}}

\makeatletter
\newcommand{\removewidetextbottomrule}{\setbox\widetext@bot=\hbox{}}
\makeatother

\begin{document}

\title{Roles of multiphoton-added cat states in postselected quantum measurements}

\author{Janarbek Yuanbek}
\thanks{These authors contributed equally to this work.}
\affiliation{Research and Development Center for Wide Bandgap Semiconductors, Institute of Semiconductors, Chinese Academy of Sciences, Beijing 100083, China}
\affiliation{State Key Laboratory of Semiconductor Physics and Chip Technologies, Institute of Semiconductors, Chinese Academy of Sciences, Beijing 100083, China}
\affiliation{Center of Materials Science and Opto-Electronic Technology, University of Chinese Academy of Sciences, Beijing 100049, China}

\author{Bruno Tenorio}
\thanks{These authors contributed equally to this work.}
\affiliation{Wolfram Research South America, Lima 15076, Peru}
\affiliation{Departamento de Ciencias, Sección Física, Pontificia Universidad Católica del Perú, Lima 15088, Perú}

\author{Zelalem Abebe Bekele}
\thanks{These authors contributed equally to this work.}
\affiliation{State Key Laboratory of Semiconductor Physics and Chip Technologies, Institute of Semiconductors, Chinese Academy of Sciences, Beijing 100083, China}

\author{Zhi-qiang Liu}
\email[Corresponding author: ]{lzq@semi.ac.cn}
\affiliation{Research and Development Center for Wide Bandgap Semiconductors, Institute of Semiconductors, Chinese Academy of Sciences, Beijing 100083, China}
\affiliation{Center of Materials Science and Opto-Electronic Technology, University of Chinese Academy of Sciences, Beijing 100049, China}

\date{\today}

\begin{abstract}
Multiphoton-added cat states (MPACSs) offer non-Gaussian resources for
quantum information processing. However, the impact of postselection on the MPACS pointer in quantum
measurement (QM) is not fully understood. This study investigates two
aspects of MPACSs. First, as optical pointers in von
Neumann measurements, MPACSs can exhibit amplified Hillery-type
amplitude-squared squeezing. Under specific parameter
conditions, they can also demonstrate integrated Wigner negativity and
intermode entanglement following auxiliary-qubit postselection.
Second, when employed as final projections in sequential two-mode Ramsey measurements, MPACSs modify the distributions of retained total-photon-number measurement records. The resulting conditional mean shifts depend on the photon-addition number and measurement-sequence length, with different final projections producing shifts of opposite signs relative to the unconditioned mean. Together, these findings demonstrate how MPACSs can serve both as nonclassical optical pointers and as final states for conditioning QM records.
\end{abstract}

\maketitle

\section{Introduction}
Schr\"odinger cat states are coherent superpositions of classically distinguishable states~\citep{Bild2023, Pedalino2026}. Spin cat states enhance magnetic-field measurements, while spatial cat states improve local energy-shift measurements~\citep{Yang2025, Zhang2026}. In superconducting circuits, cat qubits have enabled protected control and quantum error correction, with squeezing offering further protection against bit flips~\citep{Reglade2024, Putterman2025, Rousseau2026}. Similarly, nuclear-spin cat states have enabled encoded Pauli operations in silicon~\citep{XiYu2025}. Beyond these established platforms, repeated photon addition provides an alternative method for tailoring cat-state properties \citep{PhysRevA.110.023703, PhysRevA.111.L040601}. 
The resulting multiphoton-added cat states (MPACSs) exhibit distinctive photon-number statistics, Hillery-type amplitude-squared squeezing (ASS), Wigner negativity, and photon-addition-dependent parity
\cite{Santiago2026PRA, PhysRevA.110.023703, PhysRevA.111.L040601}. These findings raise an open question: how do measurement backaction and postselection further modify the nonclassical properties of MPACSs, beyond the effects of photon addition alone?

\begin{figure}[t]
\centering
\includegraphics[width=\linewidth]{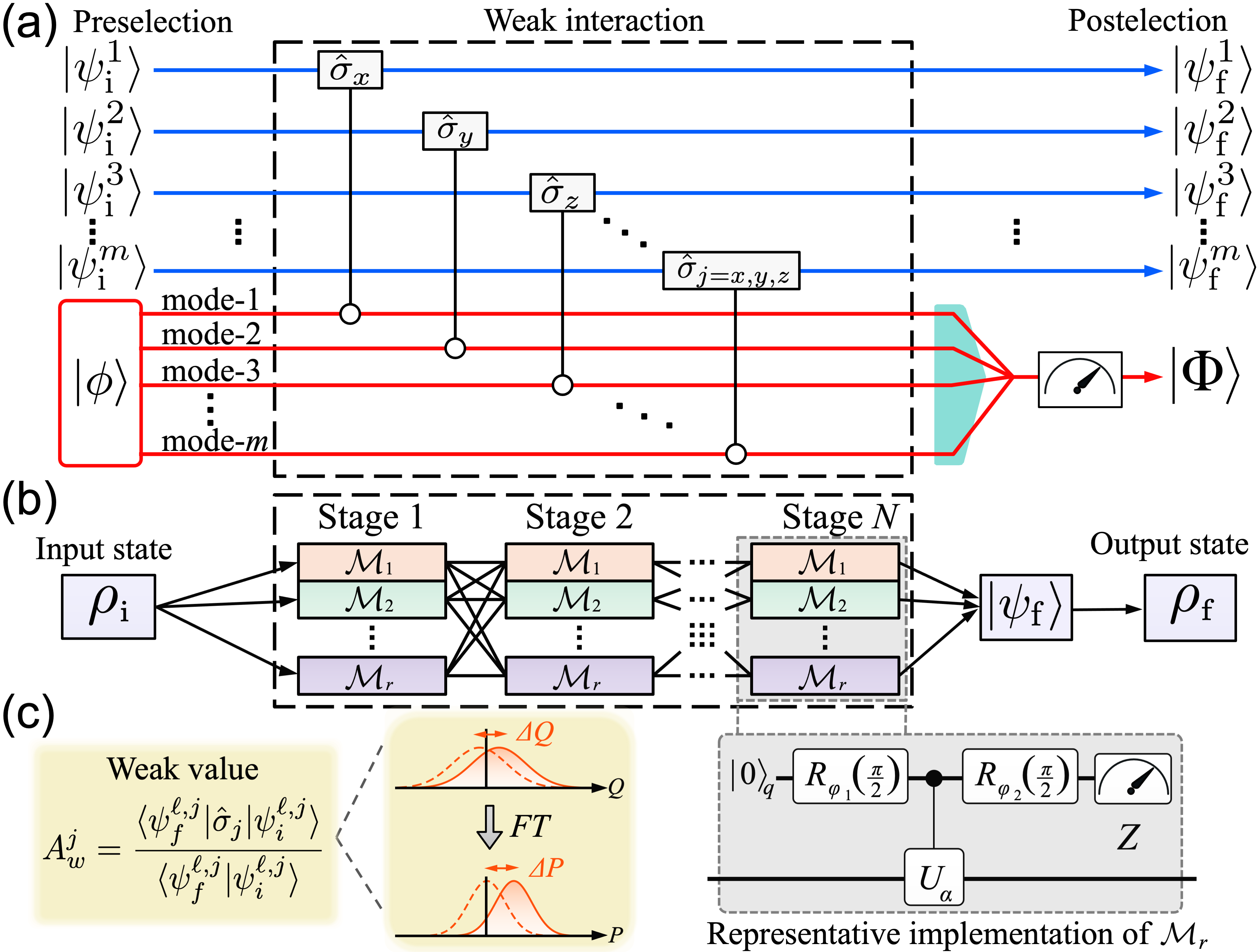}
\caption{
(a) Preselected auxiliary qubits interact with
MPACS pointers via von Neumann coupling, followed by
postselection and conditional pointer readout.
(b) Sequential indirect measurements through $N$
interactions and binary readouts,
followed by final MPACS postselection of measurement trajectories.
(c) WV-induced pointer shifts in the position and momentum representations, connected by a Fourier transform ($\textit{FT}$).
\label{fig.1} }
\end{figure}

Postselected von Neumann measurements (PVNMs) provide a complementary approach to non-Gaussian state engineering. This framework involves an auxiliary system interacting with an optical pointer, followed by postselection, which conditionally transforms the pointer state. In the weak-coupling regime, the leading response is characterized by a complex weak value (WV), while the exact conditional operator precisely describes transformations at finite interaction strength
\cite{PhysRevLett.60.1351, RevModPhys.86.307}. 
This mechanism has been used for signal amplification and to modify the squeezing, phase-space structure, and nonclassicality across various optical pointers, including single-photon-added coherent states \cite{PhysRevA.105.022210}, squeezed vacuum \cite{PhysRevA.110.052611}, orbital-angular-momentum pointers \cite{tnvf-nrq4}, and pair-coherent pointer states \cite{xldj-cz67}. More recently, postselected weak measurements (WMs) have been used for the conditional preparation and enhancement of non-Gaussian optical states \cite{Yao2026NonGaussian}.
These developments prompt two related inquiries regarding MPACSs in postselected measurements. First, how does auxiliary postselection, integrated with photon addition and finite interaction strength, modify their nonclassical properties and intermode correlations? Second, how does an MPACS used as a final projection, rather than as an initial pointer, condition the measurement records generated by repeated indirect measurements? These unresolved questions motivated us to explore an integrated approach that combines PVNMs with MPACSs.

In this work, we consider two complementary measurement schemes: PVNMs with MPACS pointers [Fig.~\ref{fig.1}\textcolor{blue}{(a)}] and sequential repeated indirect measurements (RIMs) with final MPACS postselection [Fig.~\ref{fig.1}\textcolor{blue}{(b)}]. In the first scheme, we investigate how auxiliary-qubit postselection modifies Hillery-type amplitude-squared squeezing, integrated Wigner negativity, and intermode entanglement, and we examine the sensitivity of the conditional phase-space nonclassicality to photon loss. 
In the second scheme, we investigate sequential two-mode Ramsey measurements of total photon number followed by a final MPACS projection. We examine how photon addition and sequence length affect the retained measurement-record distributions, using the WV expression to characterize the leading response and exact Kraus operators to describe finite sequences. We also examine the dependence of the conditional statistics on the relative phase of the input fields.
Together, these schemes illustrate two complementary roles of MPACSs in postselected measurements: as nonclassical optical pointers and as final postselected states.


This paper is organized as follows. Sections~\ref{sec:framework},~\ref{sec:nonclassical}, and~\ref {sec:intermode-entanglement} establish the PVNM framework and investigate squeezing, Wigner negativity, photon-loss sensitivity, and intermode entanglement. Section~\ref{sec:sequential} examines sequential two-mode Ramsey measurements with MPACS postselection. Section~\ref{sec:conclusion} summarizes the main findings,
discusses experimental considerations and future directions,
followed by computational methods in Sec.~\ref{sec:methods}.


\section{Theoretical framework}\label{sec:framework}
We define the normalized MPACS pointer state as
\begin{equation}\label{initalstate}
|\phi\rangle
=\mathbb N_{m,k}^{-1/2}
\prod_{j=1}^{m}(\hat a_j^\dagger)^k
\left(
|\alpha\rangle^{\otimes m}
+e^{i\varphi}|-\alpha\rangle^{\otimes m}
\right),
\end{equation}
where 
$
\mathbb{N}_{m,k}=2(k!)^m [ L_k(-|\alpha|^2)^m +\cos(\varphi) e^{-2m|\alpha|^2} L_k(|\alpha|^2)^m  ],
$
with $L_k$ denoting the Laguerre polynomial. Here, $m$ is the number of optical modes, $k$ is the photon-addition number per mode, and $\alpha=re^{i\phi}(r\geq0)$. The relative phase $\varphi=0,\pi/2,\pi$ specifies the even, Yurke–Stoler, and odd cat-state branches before photon addition~\cite{Agarwal2012}, respectively. We consider parameters for which $\mathbb{N}_{m,k}>0$.
As shown in Fig.~\ref{fig.1}\textcolor{blue}{(a)}, it couples the $m$-mode multiphoton-added cat pointer $|\phi\rangle$ to $m$ independently prepared two-level auxiliaries, one per optical mode. The index $\ell=1,\ldots,m$ labels the corresponding auxiliary--mode pairs. The interaction involves the auxiliary observable $\hat A_j=\hat\sigma_j$, where $j\in\{x,y,z\}$ denotes the selected Pauli axis, held fixed throughout the interaction.

In the orthonormal basis of horizontal and vertical polarization states $\{|H\rangle,|V\rangle\}$, the preselected states are $|\psi_i^{\ell,x}\rangle=c_{\ell,+}|H\rangle+c_{\ell,-}|V\rangle$, $|\psi_i^{\ell,y}\rangle=c_{\ell,+}|H\rangle+i c_{\ell,-}|V\rangle$, and $|\psi_i^{\ell,z}\rangle=\cos(\delta_1/2)|H\rangle+e^{i\delta_2}\sin(\delta_1/2)|V\rangle$. The common amplitude coefficients are $c_{\ell,\pm}=[\cos(\delta_1/2)\pm e^{i\delta_2}\sin(\delta_1/2)]/\sqrt2$, where $\delta_1$ and $\delta_2$ specify population mixing and relative phase in the selected Pauli eigenbasis. The same preparation angles are used for all auxiliaries. For the axis selected for auxiliary $\ell$, we denote the corresponding preselected state by $|\psi_i^\ell\rangle$. Before the interaction, the composite state of the auxiliaries and optical pointer is
\begin{equation}
|\Psi_{\mathrm{in}}\rangle
=\bigotimes_{\ell=1}^{m}|\psi_i^\ell\rangle \otimes|\phi\rangle.
\end{equation}
The auxiliaries form a product state and are initially uncorrelated with the optical pointer.
Setting $\hbar=1$ and free evolution neglected during a pulse of duration $T$, the interaction Hamiltonian is
\begin{equation}
\hat H_\ell^{j}
=g_\ell(t)\hat A_j\otimes\hat p_\ell.
\end{equation}
Here, $g_\ell(t)$ is the real coupling envelope, and $\hat p_\ell=i(\hat a_\ell^\dagger-\hat a_\ell)/(2\sigma)$ is the optical momentum, with $\sigma>0$ the vacuum position uncertainty. The operators $\hat a_\ell$ and $\hat a_\ell^\dagger$ annihilate and create photons in mode $\ell$, respectively. We define the dimensionless interaction strength $s_\ell=\sigma^{-1}\int_0^T g_\ell(t)\,dt$. The exact local propagator $\hat U_\ell^{j}=\exp \spare -i\int_0^T\hat H_\ell^{j} dt \spareclose
=[(\hat I+\hat A_j)\otimes\hat D_\ell \left(s_\ell/2\right)
+(\hat I-\hat A_j)\otimes\hat D_\ell \left(-s_\ell/2\right)]/2,
$
where $\hat I$ is the auxiliary identity and $\hat D_\ell(\pm s_\ell/2)=\exp \spare \pm s_\ell(\hat a_\ell^\dagger-\hat a_\ell)/2 \spareclose $ are the $\textit{displacement}$ operators of mode $\ell$. Interactions on distinct auxiliary--mode pairs commute, allowing the joint evolution to factorize.
After the interaction, the auxiliaries are postselected onto $|\psi_f^{\ell,x}\rangle=|\psi_f^{\ell,y}\rangle=|H\rangle$ and $|\psi_f^{\ell,z}\rangle=(|H\rangle+|V\rangle)/\sqrt2$, with the corresponding chosen-axis state denoted by $|\psi_f^\ell\rangle$. The resulting conditional optical operator $\hat K_\ell=\langle\psi_f^\ell|\hat U_\ell^{j}|\psi_i^\ell\rangle$ takes the form
\begin{equation}
\hat K_\ell
=\frac{\langle\psi_f^\ell|\psi_i^\ell\rangle}{2}
\left[
\eta_{+}\hat D_\ell\!\left(\frac{s_\ell}{2}\right)
+\eta_{-}\hat D_\ell\!\left(-\frac{s_\ell}{2}\right)
\right],
\end{equation}
where $\eta_{\pm}\equiv1\pm A_w^{j}$ weight the opposite displacements, and $A_w^{j}$ is the auxiliary WV. For nonzero auxiliary overlaps, the prescribed preparations and postselections give
\begin{align}\label{eq:Aw}
A_w^{j}
&=\frac{\langle\psi_f^{\ell,j}|\hat\sigma_j|\psi_i^{\ell,j}\rangle}{\langle\psi_f^{\ell,j}|\psi_i^{\ell,j}\rangle}
=\frac{1-e^{i\delta_2}\tan(\delta_1/2)}{1+e^{i\delta_2}\tan(\delta_1/2)}.
\end{align}

The three settings here share the same WV of $A_w^{x}=A_w^{y}=A_w^{z}\equiv A_w$ and the auxiliary overlap $c_{\ell,+}$, yielding the same exact optical map at fixed $\delta_1,\delta_2,s_\ell$.
Consequently, the same conditional optical operation can then be implemented along an experimentally accessible axis, provided that the auxiliary preparation and postselection are matched accordingly.
An event is accepted when all auxiliaries reach their prescribed postselected states. The joint conditional operator $\hat K=\bigotimes_{\ell=1}^{m}\hat K_\ell$ gives the success probability
\begin{equation}\label{eq:Ps}
P_s=\langle\phi|\hat K^\dagger\hat K|\phi\rangle,
\end{equation}
which includes all projection amplitudes. For $P_s>0$, using $\hat D_\ell^\dagger(s_\ell/2)=\hat D_\ell(-s_\ell/2)$, the normalized optical state before readout is
\begin{equation}\label{eq:outstate}
|\Phi\rangle
=\frac{1}{\sqrt{P_s}}
\prod_{\ell=1}^{m}
\frac{\langle\psi_f^\ell|\psi_i^\ell\rangle}{2}
\left[
\eta_{+}\hat D_\ell\!\left(\frac{s_\ell}{2}\right)
+\eta_{-}\hat D_\ell^\dagger\!\left(\frac{s_\ell}{2}\right)
\right]
|\phi\rangle.
\end{equation}

\begin{figure}[t]
\centering
\includegraphics[width=\linewidth]{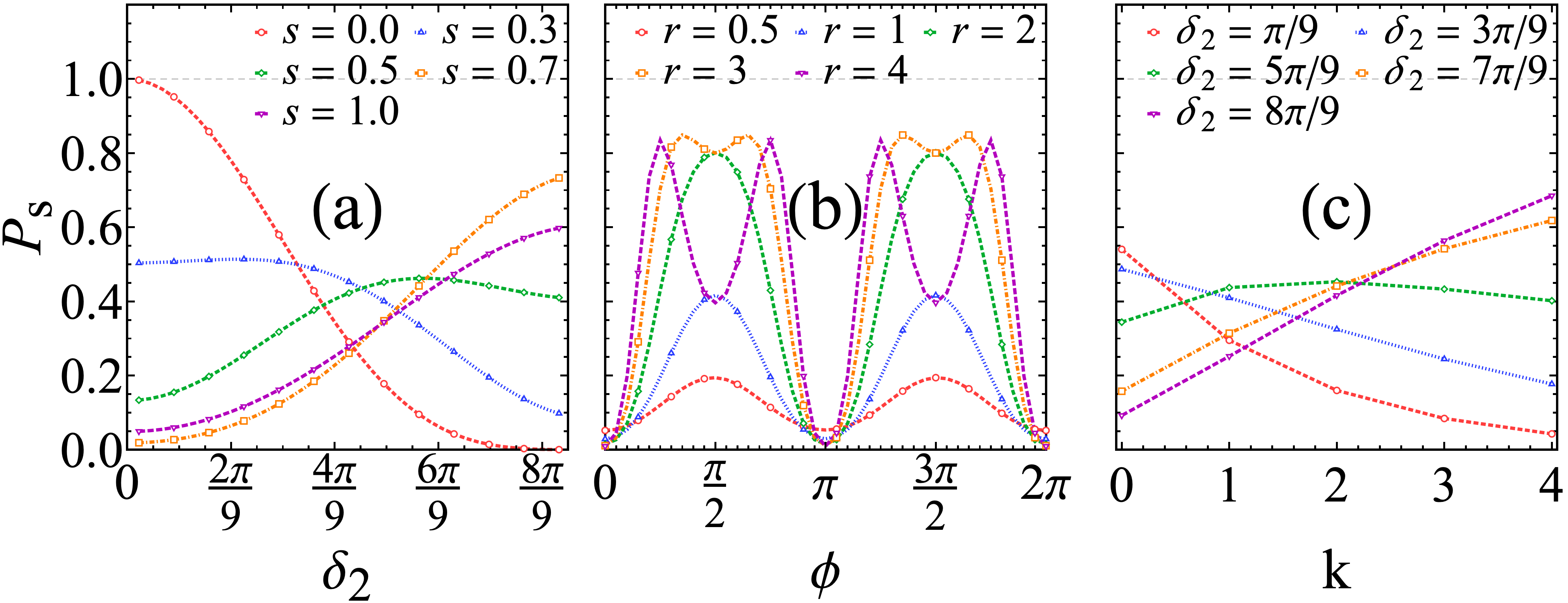}
\caption{ 
Postselection success probability rate $P_{\rm s}$ versus (a) $\delta_2$ for different $s$, (b) $\phi$ for different $r$, and (c) $k$ for different $\delta_2$. Unless varied along an axis or in the legend, the parameters are $r=1$, $k=m=2$, $\varphi=\phi=\delta_1=\pi/2$, $s=0.5$, and $\delta_2=8\pi/9$.
\label{fig.2} }
\end{figure}

Although the conditional operator factorizes, input correlations generally prevent $P_s$ from factorizing into single-mode probabilities. When all $s_\ell=0$, the accepted state recovers $|\phi\rangle$ up to a global phase.
Figure \ref{fig.2} shows the dependence of the success probability $P_{\rm s}$, as defined in Eq.~\eqref{eq:Ps}, on various system parameters. A substantial increase in $P_{\rm s}$ is observed for finite but relatively strong coupling and large WV [Figs.~\ref{fig.2}\textcolor{blue}{(a)} and \ref{fig.2}\textcolor{blue}{(b)}]. Moreover, the dependence of $P_{\rm s}$ on the photon-addition order $k$ varies with the auxiliary-state phase $\delta_2$ [Fig.~\ref{fig.2}\textcolor{blue}{(c)}]. For small $\delta_2$, $P_{\rm s}$ decreases as $k$ increases, whereas this trend reverses at large $\delta_2$.
Section~S1 of the Supplemental Material (SM)~\cite{SI} gives the exact expression for the multimode success probability and its limiting cases. These findings clarify how coupling, photon-addition order, and auxiliary-state phases affect the success probability, thereby informing the choice of experimental parameters.

\section{Nonclassical properties}\label{sec:nonclassical}
\subsection{Amplitude-squared squeezing}
Quantum squeezing, characterized by reduced fluctuations in suitable observables, is an important resource for quantum sensing \cite{Lawrie2019, Nishino2024}. To characterize higher-order quantum fluctuations in multimode MPACSs, we extend the Hillery amplitude-squared quadrature \cite{Hillery1987} to multimode fields within the framework of multimode bosonic representations and generalized squeezing theory \cite{Hillery1989, LoLiu1993, Trifonov1997, Brauer2025}. The corresponding collective quadrature is defined as
$
\hat{y}_{\theta}^{(m)}=\sum_{j=1}^{m}(\hat{a}_{j}^{2}e^{i\theta}+\hat{a}_{j}^{\dagger 2}e^{-i\theta})/2,
$
where $\theta$ denotes the quadrature phase. Its variance is given by $(\Delta y_{\theta}^{(m)})^{2}=\langle(\hat{y}_{\theta}^{(m)})^{2}\rangle-\langle\hat{y}_{\theta}^{(m)}\rangle^{2}$. The bosonic commutation relations yield $[\hat{y}_{\theta}^{(m)},\hat{y}_{\theta-\pi/2}^{(m)}]=i(2\sum_{j=1}^{m}\hat{n}_{j}+m)$, where $\hat{n}_{j}=\hat{a}_{j}^{\dagger}\hat{a}_{j}$. Accordingly, the Robertson uncertainty relation \cite{Robertson1929} establishes the reference variance for collective ASS, leading to the criterion
\begin{equation}
    Y_m(\theta)=(\Delta y_{\theta}^{(m)})^{2}-\left(\sum_{j=1}^{m}\langle\hat{n}_{j}\rangle+\frac{m}{2}\right)<0.
\end{equation}
Since $Y_m(\theta)$ corresponds to the normally ordered variance of the collective quadrature, the condition $Y_m(\theta)<0$ provides a sufficient criterion for nonclassicality of the multimode field \cite{Hillery1987, Miranowicz2010, Ohst2025}. For $m=1$, this criterion reduces to the conventional Hillery ASS criterion, $Y(\theta)=(\Delta y_{\theta})^{2}-(\langle\hat{a}^{\dagger}\hat{a}\rangle+1/2)<0$ \cite{Hillery1987}, whereas for $m>1$, the collective variance incorporates both local quadratic fluctuations and intermode covariances.

\begin{figure}[t]
\centering
\includegraphics[width=\linewidth]{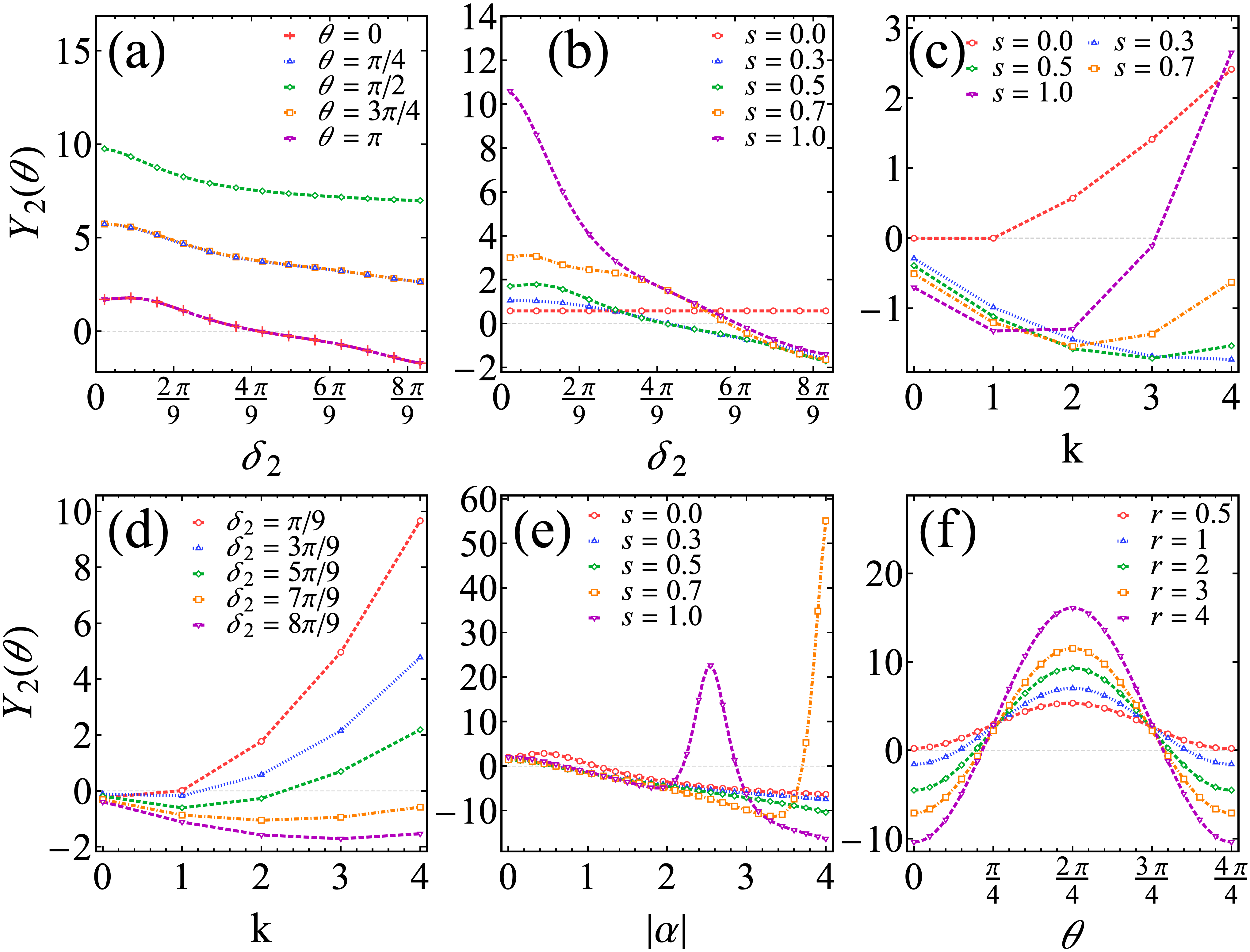}
\caption{
ASS of the final pointer state $\ket{\Phi}$. Panels (a)--(b) show $Y_2(\theta)$ versus $\delta_2$ for varying $\theta$ and $s$, respectively; (c)--(d) show its dependence on $k$ for varying $s$ and $\delta_2$; (e) shows its dependence on $|\alpha|$ for varying $s$, and (f) shows its dependence on the quadrature phase $\theta$ for varying $r$. Unless varied along an axis or in the legend, the parameters are $r=1$, $\varphi=\phi=\delta_1=\pi/2$, $s=0.5$, $\delta_2=8\pi/9$, $k=m=2$, and $\theta=0$. The dashed line denotes $Y_2(\theta)=0$.
\label{fig.3} }
\end{figure}

This criterion extends conventional quadrature squeezing to quadratic field observables, capturing higher-order nonclassical fluctuations beyond linear quadratures \cite{Brauer2025, Kuchar2025,qfnt-6drh}.
Figure~\ref{fig.3} summarizes the postselected Hillery parameter $Y_m(\theta)$,
where $Y_m(\theta)<0$ indicates ASS. 
The variation of $Y_2(\theta)$ with $\delta_2$ depends strongly on $\theta$. For certain phases ($\theta=0,\pi$), increasing $\delta_2$ drives $Y_2(\theta)$ further into the negative region, indicating a clear phase dependence of the postselection-controlled ASS [Fig.~\ref{fig.3}\textcolor{blue}{(a)}].
The effect of the interaction strength $s$ also depends on $\delta_2$. Increasing $s$ weakens squeezing at small $\delta_2$, whereas it lowers $Y_2(\theta)$ and can restore negative values for $\delta_2>5\pi/9$  [Fig.~\ref{fig.3}\textcolor{blue}{(b)}].
For $\delta_2=8\pi/9$, $Y_2(0)$ decreases from $k=0$ to $k=3$ at both $s=0.3$ and $s=0.5$. At $s=0.5$, it increases again at $k=4$ [Fig.~\ref{fig.3}\textcolor{blue}{(c)}].  
Consistently, photon addition generally increases
$Y_2(\theta)$ at smaller $\delta_2$, whereas larger
$\delta_2$ favors ASS enhancement, with the strongest
squeezing occurring at $k=3$ for $\delta_2=7\pi/9$
and $8\pi/9$ [Fig.~\ref{fig.3}\textcolor{blue}{(d)}].
As $\theta$ varies, $Y_2(\theta)$ takes both
negative and positive values, revealing
alternating squeezing and anti-squeezing
behavior.
Increasing $r$
strengthens the phase-dependent modulation
of $Y_2(\theta)$, resulting in more pronounced
negative minima and positive maxima [Fig.~\ref{fig.3}\textcolor{blue}{(f)}]. At larger
interaction strengths, $Y_2(\theta)$ varies
nonmonotonically with $|\alpha|$, exhibiting
both squeezed and nonsqueezed regions [Fig.~\ref{fig.3}\textcolor{blue}{(e)}].
Overall, Fig.~\ref{fig.3} 
demonstrates that postselection
enables conditional control of higher-order
quantum fluctuations in MPACSs, with the
enhancement of Hillery-type ASS depending on the
interaction strength, auxiliary-state phase,
and photon-addition number.

\subsection{Wigner function negativity}
\begin{figure}
\centering
\includegraphics[width=\linewidth]{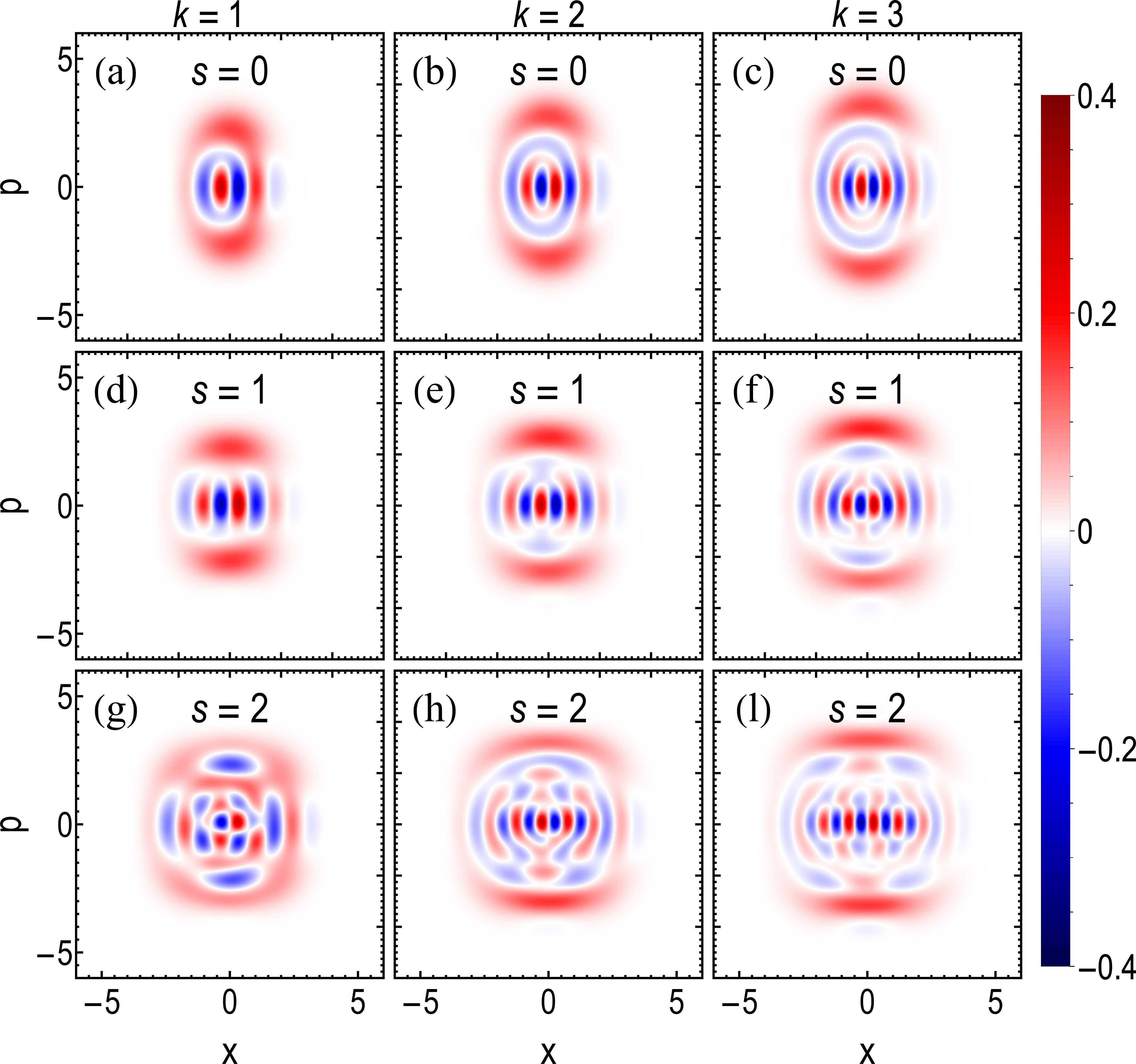}
\caption{ Wigner quasiprobability distributions of the final pointer state $\ket{\Phi}$ in the coordinates $Q=\sqrt{2}\,x$ and $P=\sqrt{2}\,p$, with positive $P$ upwards. Rows correspond to $s=0,1,2$ from top to bottom, and columns correspond to $k=1,2,3$ from left to right. Here, we choose the parameters $m=r=1$, $\varphi=\phi=\delta_1=\pi/2$, and $\delta_2=8\pi/9$. The color scale shows the normalized Wigner density $W(Q/\sqrt{2},P/\sqrt{2})/2$.
\label{fig.4} }
\end{figure}

We characterize the phase-space nonclassicality of the postselected state $|\Phi\rangle$ using its Wigner quasiprobability distribution \cite{sp7n-q2s1,PhysRevLett.76.4344,Kenfack2004}, as follows:
\begin{equation}\label{wigner}
W(x,p)=
\frac{2}{\pi}
\langle\Phi|
\hat{D}(x+ip)\hat{\Pi}\hat{D}^\dagger(x+ip)
|\Phi\rangle,
\end{equation}
where $\hat{\Pi}=(-1)^{\hat a^\dagger \hat a}$ denotes the photon-number parity operator. Negative values of $W(x,p)$ provide a signature of phase-space nonclassicality.
Figure~\ref{fig.4} 
illustrates how postselection modifies
the Wigner quasiprobability distributions of
MPACSs for different interaction strengths
and photon-addition numbers.
The case $s=0$ corresponds to the initial MPACS and provides a reference for identifying
measurement-induced changes [Figs.~\ref{fig.4}\textcolor{blue}{(a)}--\ref{fig.4}\textcolor{blue}{(c)}].
At finite coupling, postselection modifies
the spatial distribution of positive and
negative Wigner-function regions, with the
resulting phase-space structure depending
on both $s$ and $k$.
The corresponding Wigner distributions
for photon-added even ($\varphi=0$) and
odd ($\varphi=\pi$) cat states, together
with their parity-dependent phase-space
structures, are presented in Sec.~S2
of the SM~\cite{SI}.

To quantify these phase-space changes,
we employ the integrated Wigner negativity \cite{Kenfack2004},
$
\mathcal N_W=(\iint_{\mathbb R^2}|W(x,p)|\,dx\,dp-1)/2,
$
where $W$ is normalized to unit integral. The postselection-induced change is defined
as $\Delta\mathcal{N}_W=
\mathcal{N}_W^{\mathrm{out}}-
\mathcal{N}_W^{\mathrm{in}}$,
with the corresponding $s=0$ state
serving as the input reference.
For the parameters considered in Fig.~\ref{fig.4}, postselection at $s=2$ enhances the integrated Wigner negativity for all three photon-addition numbers. The gain $\Delta\mathcal{N}_W$ decreases
with increasing $k$, taking values of
$0.288$, $0.198$, and $0.086$ for
$k=1$, $2$, and $3$, respectively. For $k=1$ and $s=2$, $\mathcal{N}_W$
increases from $0.319$ to $0.607$,
corresponding to a relative enhancement
of $90.2\%$, with a postselection
success probability of $P_s=0.362$. In contrast, at $s=1$, the change is
negligible for $k=1$, while
$\Delta\mathcal{N}_W=-0.029$ and
$-0.009$ for $k=2$ and $3$,
respectively.

An ordinary phase-space displacement
preserves $\mathcal{N}_W$, whereas
discarding the auxiliary measurement
outcome produces an unconditioned
mixture satisfying
$\mathcal{N}_W^{\mathrm{un}}
\leq\mathcal{N}_W^{\mathrm{in}}$.
Here, the superscripts $\mathrm{un}$
and $\mathrm{in}$ refer to the
unconditioned and initial states,
respectively.
These control calculations indicate
that the conditional enhancement of
Wigner negativity arises from
coherence between the two displacement
branches, rather than from an ordinary
phase-space displacement alone.
The complete Wigner-negativity and
postselection-probability data are
provided in Table~S1 of the SM~\cite{SI}. Section~S3 of the SM details the control
states, phase-space coordinate conventions,
and numerical convergence checks with
respect to the phase-space grid,
integration window, and Fock-space truncation.
For the balanced auxiliary setting used
in Fig.~\ref{fig.4}, dephasing in the coupling eigenbasis before the same final projection
produces a normalized displacement mixture
with Wigner function $W^{\mathrm{un}}$
and an acceptance probability of $1/2$
(Sec.~S3 of the SM~\cite{SI}). Using the phase-space convention of Eq.~(\ref{wigner}), the coherent contribution can be expressed as
$
P_s W(x,p)- W_{\mathrm{un}}(x,p)/2
=W_{\mathrm{in}}(x,p)\cos(2sp+\delta_2)/2,
$
where $W_{\mathrm{in}}$ denotes
the Wigner function of the initial MPACS. The dephased mixture obeys $\mathcal N_W^{\mathrm{un}}\leq\mathcal N_W^{\mathrm{in}}$, so a positive $\Delta\mathcal N_W$ requires coherence between the displacement branches in this protocol. For $k=1$ and $s=2$, the dephased
control yields $\mathcal N_W^{\mathrm{un}}=0.31489$, as reported in Table~S1 of the SM. Per the prepared MPACS, the negative volume contributed by the accepted outcome is $P_s\mathcal N_W^{\mathrm{out}}=0.21972$ for coherent postselection and $\mathcal N_W^{\mathrm{un}}/2=0.15744$ for the dephased control. These values include the probability of the selected auxiliary outcome.

\begin{table}[t]
\caption{
Integrated Wigner negativity and initial negative-peak loss sensitivity for the $\vert \phi\rangle $ and $\vert \Phi \rangle$, with parameters as in Fig.~\ref{fig.4}. Here, $\eta=0.8$ denotes $20\%$  photon loss, and $R_{\rm peak}$ is defined in Eq.~(\ref{eq:peak-loss-sensitivity}). Dashes indicate that $P_{\rm s}$ does not apply to the $\vert \phi\rangle $.}
\label{tab:photon-loss-results}
\centering

\begin{tabular*}{\columnwidth}{@{\extracolsep{\fill}}ccrrrr}\hline\hline
$k$ & $s$ & $P_s$ & $\mathcal N_W(1)$ & $\mathcal N_W(0.8)$ & $R_{\mathrm{peak}}$ \\

0 & 0 & ---   & 0.153 & 0.058 & 2.865 \\
0 & 2 & 0.542 & 0.351 & 0.146 & 2.751 \\

1 & 0 & ---   & 0.319 & 0.088 & 5.063 \\
1 & 2 & 0.362 & 0.607 & 0.164 & 9.674 \\

2 & 0 & ---   & 0.405 & 0.078 & 7.695 \\
2 & 2 & 0.454 & 0.602 & 0.104 & 11.854 \\

3 & 0 & ---   & 0.455 & 0.062 & 10.430 \\
3 & 2 & 0.649 & 0.541 & 0.080 & 11.831 \\
\hline\end{tabular*}

\end{table}

\subsection{Photon-loss sensitivity}
\label{sec:photon-loss-sensitivity}

The conditional enhancement of Wigner negativity
discussed above characterizes the pointer state
immediately after successful postselection. We next investigate whether these gains
persist under photon loss and whether
postselection reduces the sensitivity
of the resulting states to attenuation. The unperturbed and postselected states undergo the same vacuum pure-loss channel, $\rho_{\nu,\eta}=\mathcal L_\eta(\rho_\nu)$, where $\nu\in\{\vert \phi\rangle,\vert \Phi \rangle \}$ and $\eta$ is the intensity transmissivity~\cite{PhysRevA.84.042311}. Attenuation is applied after the auxiliary projection and before optical readout.

We characterize the initial loss sensitivity through the relative decay of the deepest negative Wigner value~\cite{PhysRevLett.120.073603}. Defining its magnitude as $M_\nu(\eta)=-\min_{x,p}W_{\nu,\eta}(x,p)>0$, and assuming that the minimum varies smoothly near the lossless limit, we evaluate
\begin{equation}
R_{\mathrm{peak}}^\nu
=
\left.
\frac{1}{M_\nu(\eta)}
\frac{\mathrm dM_\nu(\eta)}{\mathrm d\eta}
\right|_{\eta=1}.
\label{eq:peak-loss-sensitivity}
\end{equation}

A smaller $R_{\mathrm{peak}}^\nu$ indicates better initial relative retention of the negative peak under weak attenuation.
The integrated Wigner negativity $\mathcal N_W$ provides a complementary measure of the total negative volume in phase space~\cite{Kenfack2004}. At matched transmissivity, a positive $\Delta\mathcal N_W(\eta)=\mathcal N_W^{\mathrm{out}}(\eta)-\mathcal N_W^{\mathrm{in}}(\eta)$ identifies a surviving conditional gain, whereas $R_{\mathrm{peak}}^{\mathrm{out}}<R_{\mathrm{peak}}^{\mathrm{in}}$ identifies reduced initial sensitivity of the negative peak. These comparisons distinguish enhanced negativity from improved retention and are considered alongside $P_s$ to account for the probabilistic cost of preparing the conditional pointer~\cite{PhysRevA.100.022341}.

The conditional enhancement of integrated Wigner negativity survives finite photon loss (Table~\ref{tab:photon-loss-results}). After $20\%$ loss, the postselected state with $k=1$ and $s=2$ retains a negativity of $0.164$, compared with $0.088$ for the input reference. This corresponds to an enhancement factor of approximately $1.86$ at a success probability of $0.362$. For $k=2$, the corresponding enhancement is approximately $33\%$, with a success probability of $0.454$. Notably, these results show that successful postselection can yield MPACSs with greater integrated Wigner negativity after the same attenuation, even though the deepest negative Wigner peak exhibits a faster initial relative decay. This distinction reflects the difference between the global phase-space nonclassicality captured by the integrated negativity and the local behavior of the most negative Wigner peak.

\section{Intermode entanglement}\label{sec:intermode-entanglement}

Beyond the squeezing and Wigner negativity discussed
above, the multimode structure of MPACSs defined
in Eq.~(\ref{initalstate})
allows us to investigate quantum
correlations between different optical modes
for $m\geq2$
~\cite{55bj-gmdv,Jebli_2024}.
We quantify intermode entanglement using the
entanglement entropy~\cite{Foulds_2024} and investigate
how the conditional transformation in Eq.~(\ref{eq:outstate}) modifies the correlations between optical modes.

We consider the bipartition between the first optical
mode and the remaining $m-1$ modes. For the postselected pointer state $|\Phi\rangle$,
the entanglement entropy across this bipartition
is given by~\cite{Foulds_2024}
\begin{equation}
E_{\Phi}
=-\operatorname{Tr}\!\left(\rho_1\log_2\rho_1\right)
=-\sum_j\lambda_j\log_2\lambda_j,
\label{eq:entanglement-entropy}
\end{equation}
where $\rho_1=\mathrm{Tr}_{2,\ldots,m}
(|\Phi\rangle\langle\Phi|)$ denotes the reduced
density operator of the first optical mode,
and $\lambda_j$ are its eigenvalues. The initial MPACS is a coherent superposition
of two multimode product states and therefore
has a Schmidt rank of at most two across
the chosen bipartition. Since the conditional transformation
factorizes into local operators,
postselection cannot increase
the Schmidt rank across this bipartition. Consequently, the entanglement entropy is bounded by $E_\Phi\leq\log_2 2=1$. Thus, $0\leq E_\Phi\leq1$, where $E_\Phi=0$
indicates separability across the chosen
bipartition, while $E_\Phi=1$ corresponds
to maximal entanglement within the
Schmidt-rank-two subspace.

To investigate the effect of PVNMs on
intermode entanglement, we set $s_\ell=s$
for all $\ell=1,\ldots,m$ and compare
the postselected entanglement entropy
$E_\Phi$ with its initial value $E_\phi$
at fixed input parameters. At $s=0$, the normalized conditional state
recovers the initial MPACS up to a global
phase, yielding $E_\Phi=E_\phi$
provided that $P_s>0$. The zero-interaction limit therefore
provides a natural reference for
evaluating postselection-induced changes
in intermode entanglement, since the
initial MPACS may already be entangled.
We quantify the postselection-induced
change in entanglement through
$\Delta E=E_\Phi-E_\phi$,
where $\Delta E>0$ and $\Delta E<0$
indicate entanglement enhancement
and suppression, respectively. The entanglement change $\Delta E$
is evaluated alongside the postselection
success probability $P_s$ defined
in Eq.~(\ref{eq:Ps}).

\begin{figure}
\centering
\includegraphics[width=\linewidth]{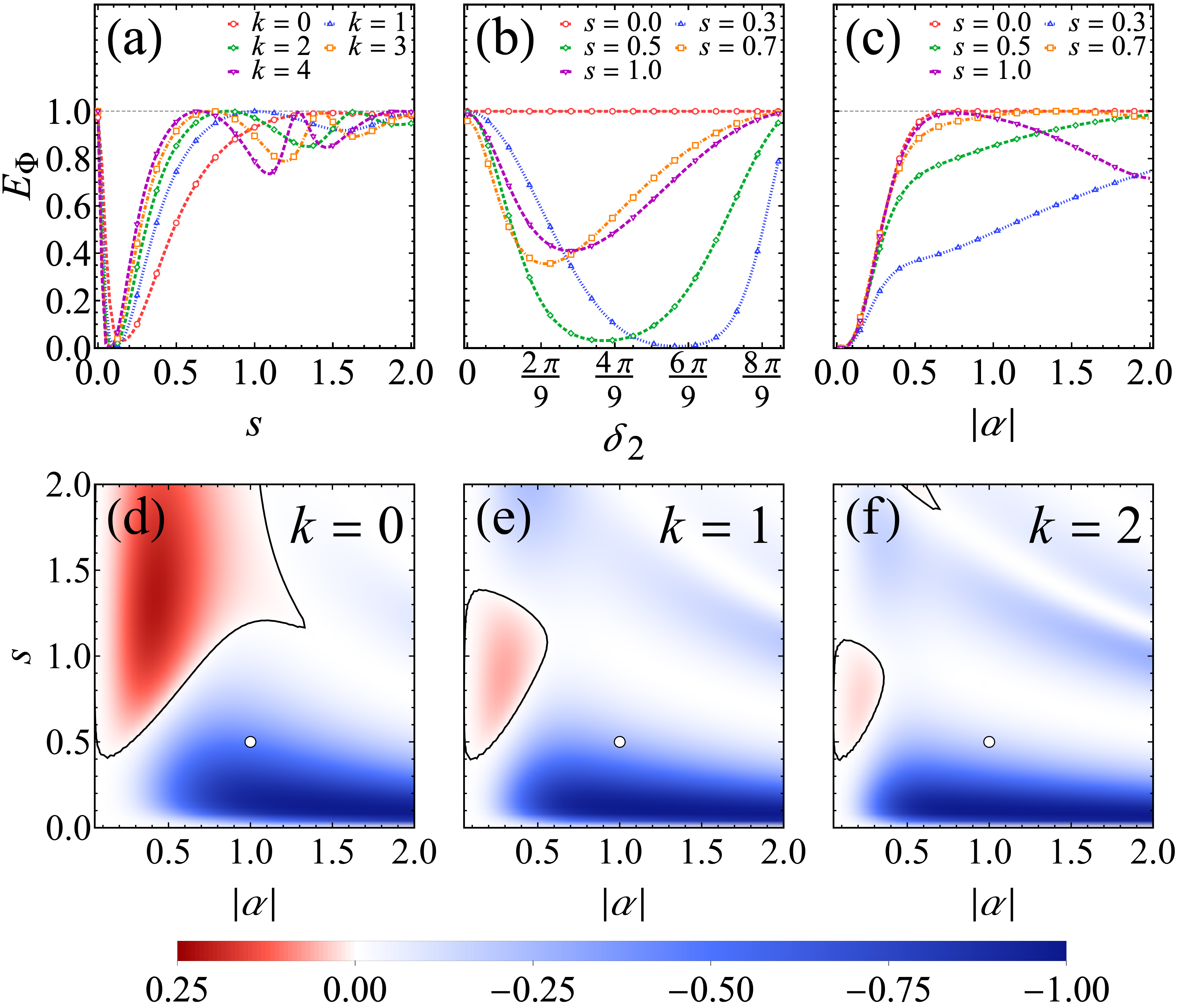}
\caption{Intermode entanglement of the postselected two-mode MPACS. (a) Entanglement entropy $E_\Phi$ versus
$s$ for different $k$; (b) versus
$\delta_2$ for different $s$; and
(c) versus $|\alpha|$ for different $s$. (d)--(f) Postselection-induced entanglement
change $\Delta E$ as a function of
$|\alpha|$ and $s$ for $k=0$, $1$,
and $2$, respectively. Red (blue) regions indicate entanglement enhancement (suppression), black contours denote $\Delta E=10^{-3}$, and white circles mark $(|\alpha|,s)=(1,0.5)$. Other parameters are $m=k=2$, $\phi=\varphi=\delta_1=\pi/2$, $\delta_2=8\pi/9$, $r=1$, and $s=0.5$, unless varied.}
\label{fig:entanglement}
\end{figure}

Figure~\ref{fig:entanglement} illustrates how the interaction
strength, auxiliary-state phase, and
coherent amplitude influence intermode
entanglement in the two-mode MPACS
($m=2$). The entanglement
entropy exhibits a pronounced nonmonotonic
dependence on $s$, initially decreasing
before recovering toward its upper bound
of $E_\Phi=1$. The photon-addition number $k$
strongly influences both the degree
of entanglement suppression and
its subsequent recovery [Fig.~\ref{fig:entanglement}\textcolor{blue}{(a)}]. The entanglement entropy also exhibits a strong dependence on the auxiliary-state phase $\delta_2$. At intermediate interaction
strengths, the entanglement entropy exhibits
pronounced minima, whereas for $s=1$,
it remains close to its maximum throughout
the plotted phase range [Fig.~\ref{fig:entanglement}\textcolor{blue}{(b)}]. The coherent amplitude $|\alpha|$
provides an additional parameter for
controlling intermode entanglement [Fig.~\ref{fig:entanglement}\textcolor{blue}{(c)}]. The entanglement approaches
its maximum at different rates depending
on $s$, while stronger interactions
can produce a nonmonotonic response
to increasing $|\alpha|$.

To further characterize the postselection-induced
changes, Figs.~\ref{fig:entanglement}\textcolor{blue}{(d)}--\ref{fig:entanglement}\textcolor{blue}{(f)} show the entanglement
difference $\Delta E$ as a function of
$|\alpha|$ and $s$ for $k=0$, $1$,
and $2$, respectively. The positive and negative values of
$\Delta E$ demonstrate that postselection
can either enhance or suppress the
intermode entanglement of the initial MPACS. For $k=0$, a relatively broad region
of entanglement enhancement appears
at intermediate and relatively large
interaction strengths [Fig.~\ref{fig:entanglement}\textcolor{blue}{(d)}]. As $k$ increases, the enhancement region
becomes progressively narrower and shifts
toward smaller $|\alpha|$ and $s$,
indicating that photon addition changes
the parameter regimes in which
postselection enhances intermode entanglement. For example, for $k=0$, $|\alpha|=0.44$,
and $s=1.36$, the entanglement entropy
increases from $E_\phi\approx0.398$
to $E_\Phi\approx0.618$, corresponding
to $\Delta E\approx0.219$, with a
postselection success probability of $P_{\rm s}\approx0.191$. These findings demonstrate that PVNMs
enable conditional control of intermode
entanglement in MPACSs, with the resulting
behavior depending on photon addition,
coherent amplitude, interaction strength,
and auxiliary-state phase. Since these changes arise from
successful postselection, their
probabilistic nature must also be
accounted for through the success
probability $P_{\rm s}$.

\section{Two-Mode Ramsey Statistics with MPACS Postselection}
\label{sec:sequential}

In the preceding sections, MPACSs were employed as optical pointers in PVNMs. Here, a two-mode MPACS instead serves as
the final postselected state following
sequential Ramsey measurements of the
total photon number. We investigate how the photon-addition
number and measurement-sequence length
influence the distributions of records
retained after postselection.

A single auxiliary qubit interacts with the two bosonic modes through photon-number-dependent couplings.
In the interaction picture, and setting
$\hbar=1$, the Hamiltonian is
\begin{equation}
    \hat H(t)
    =\hat\sigma_z\otimes
    \bigl[g_1(t)\hat n_1+g_2(t)\hat n_2\bigr],
    \label{eq:two_mode_ramsey_H}
\end{equation}
where $g_j(t)$ denotes the time-dependent coupling strength between the auxiliary qubit and mode $j$, and $\hat n_j$ is the photon-number operator of that mode.
 Since $[\hat H(t),\hat H(t')]=0$
for arbitrary $t$ and $t'$, the
time evolution is determined by
the integrated coupling strengths.
For equal integrated couplings,
$\int g_1(t)\,dt=\int g_2(t)\,dt
=\lambda/2$, the evolution operator
becomes
$\hat U=\exp(-i\lambda
\hat\sigma_z\otimes\hat A/2)$,
where $\hat A=\hat n_1+\hat n_2$
denotes the total photon-number operator.
The initial Ramsey pulse prepares
the auxiliary qubit in
$|{+x}\rangle=(|0\rangle+|1\rangle)/\sqrt{2}$. Following the interaction, the analysis
pulse and subsequent readout project
the auxiliary qubit onto
$|\mu_y\rangle=(|0\rangle+i\mu|1\rangle)/\sqrt{2}$,
corresponding to the outcome $\mu=\pm1$. 
The corresponding measurement operator acting on the two-mode system is
$\langle\mu_y|\hat U|{+x}\rangle
=(e^{-i\lambda\hat A/2}-i\mu e^{i\lambda\hat A/2})/2$.
Removing the outcome-dependent
overall phase $e^{-i\mu\pi/4}$,
which does not affect the measurement
statistics, yields the Kraus operator
\begin{equation}\label{eq:two_mode_ramsey_M}
    \hat M_\mu
    =\frac{\cos(\lambda\hat A/2)+\mu\sin(\lambda\hat A/2)}
           {\sqrt{2}}.
\end{equation}
For a normalized two-mode state $|\psi\rangle$, the probability of obtaining outcome $\mu$ is $p_\mu=\|\hat M_\mu|\psi\rangle\|^2$. The corresponding postmeasurement state is $\hat M_\mu|\psi\rangle/\sqrt{p_\mu}$, provided that $p_\mu>0$.

For each preparation of the initial two-mode state, we perform $N$ sequential Ramsey measurements, reinitializing the auxiliary qubit before each cycle and updating the two-mode state according to the measurement outcome.
Let $q$ denote the number of $\mu=+1$ outcomes in a sequence of $N$ measurements, with the remaining $N-q$ outcomes corresponding to $\mu=-1$. The collective record polarization is then defined as $X=q/N-1/2$. After completing the $N$ Ramsey cycles, we perform a single joint projection onto the final MPACS and retain the measurement record $X$ only upon successful postselection.

Within a fixed total-photon-number sector $n$, the probability of obtaining $\mu=+1$ in each Ramsey cycle is $p_+(n)=[1+\sin(\lambda n)]/2$. Consequently, before the final MPACS postselection, the count $q$ follows a binomial distribution conditioned on $n$.
\begin{equation}
    |\psi_i\rangle
    =|\beta e^{-i\theta/2}\rangle_1
     \otimes|\beta e^{i\theta/2}\rangle_2,
    \label{eq:two_mode_ramsey_input}
\end{equation}
where $\beta>0$ is the common amplitude and $\theta$ is the relative
phase of the two input fields. The opposite phase offsets can be implemented through independent coherent displacements of the two modes~\cite{WangEtAl2016TwoBoxes}. Each mode has a mean photon number of $\beta^2$, while the total photon number follows a Poisson distribution with mean $2\beta^2$, independently of the relative phase $\theta$. Averaging the photon-number-dependent binomial distributions over the initial Poisson distribution therefore yields an unconditioned distribution of $X$ that is independent of $\theta$.

We choose the final postselected state $|\psi_f\rangle=|\phi\rangle$ to be the $m=2$ MPACS defined in Eq.~\eqref{initalstate}, with $k$ photons added to each mode.
Up to a common factor, the two coherent-state branches contribute $e^z$ and $e^{-i\varphi}e^{-z}$ to the overlap between the initial and final states, where $z=2\alpha^*\beta\cos(\theta/2)$. Inserting $\hat A$ weights the two
branch contributions by $2k+z$ and $2k-z$, respectively. For a nonzero
initial--final overlap, the WV of total photon number is
therefore
\begin{equation}\label{eq:two_mode_ramsey_weak_value}
        A_w=\frac{\langle\psi_f|\hat A|\psi_i\rangle}
                {\langle\psi_f|\psi_i\rangle} 
                =2k+z\,\frac{e^z-e^{-i\varphi}e^{-z}}
                       {e^z+e^{-i\varphi}e^{-z}}.
\end{equation}

For fixed $N$, the product of the Kraus operators associated with $q$ positive outcomes has the first-order expansion $\hat M_+^q\hat M_-^{N-q}\propto\hat I+\lambda(2q-N)\hat A/2$. To leading order in $\lambda$, the mean postselected record is $\langle X\rangle_f\simeq\lambda\operatorname{Re}[A_w]/2$, whereas the unconditioned mean is $\langle X\rangle_{\mathrm{no}}\simeq\lambda\beta^2$. For positive $\lambda$, the retained mean
shifts upward when $\operatorname{Re}[A_w]>2\beta^2$ and downward when
$\operatorname{Re}[A_w]<2\beta^2$. 
Repeated Ramsey probing can resolve cavity photon number~\cite{GuerlinEtAl2007QND}, and multiphoton projections can convert a relative optical phase into a measurable detection probability~\cite{PhysRevLett.98.223601}. In our scheme, the unconditioned Ramsey count distribution is independent of the relative input phase $\theta$, yet at $\theta=\pi$ photon addition excludes $n<2k$ and the amplitudes for different photon distributions between the modes cancel for $n>2k$ (Sec.~S4 of the Supplemental Material). For the cat phase $\varphi=\pi/2$, the accepted records therefore have the binomial statistics of the $n=2k$ sector for any sequence length $N$.

\begin{figure}
\centering
\includegraphics[width=\linewidth]{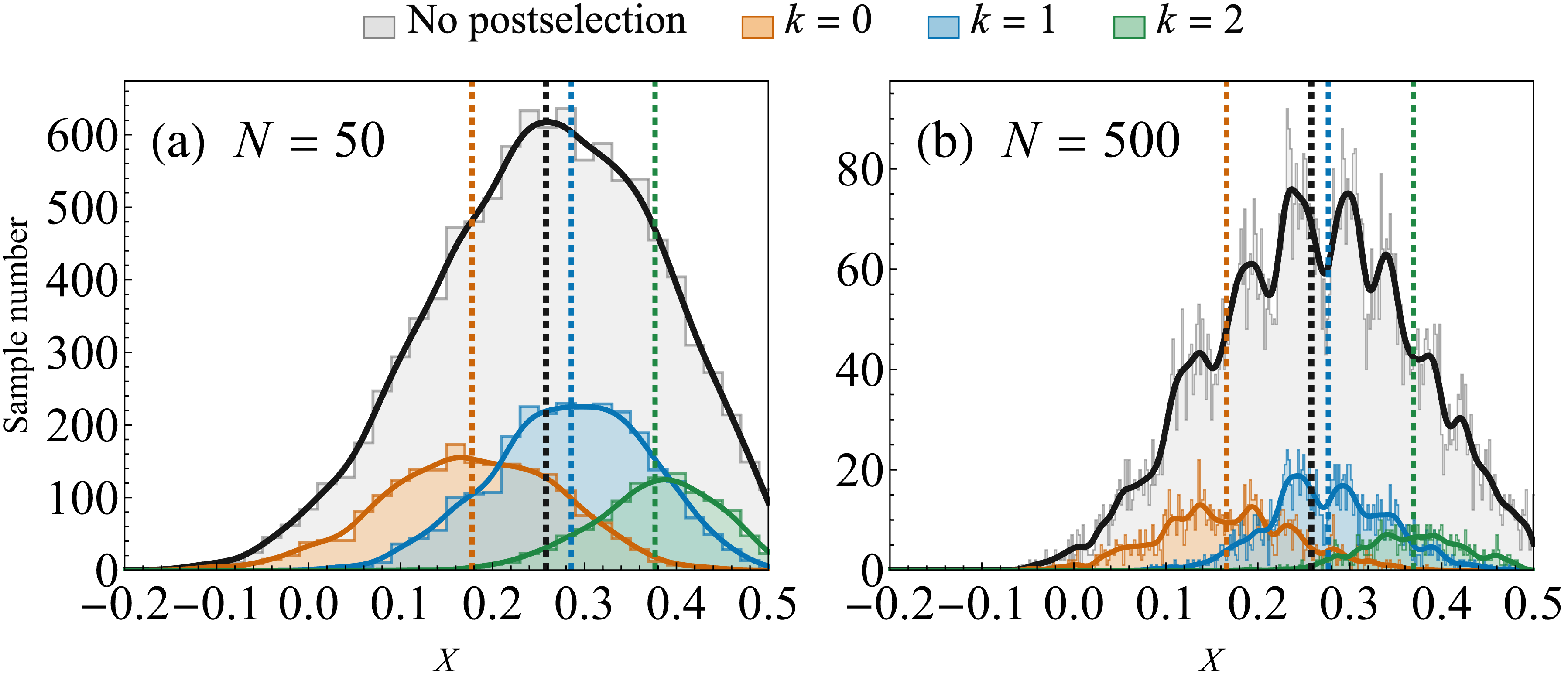}
    \caption{Monte Carlo distributions of $X$ for 
sequential two-mode Ramsey measurements with final MPACS 
postselection, where $q$ counts the $\mu=+1$ outcomes. 
Panels (a) and (b) show the results after $N=50$ and $500$ 
Ramsey cycles, respectively, using the same ensemble of 
$10^4$ simulated trajectories. Gray histograms and black 
curves represent the unconditioned ensemble, while orange, 
blue, and green correspond to records retained after MPACS 
postselection with $k=0$, $1$, and $2$, respectively. 
Histograms show raw counts, solid curves represent 
Gaussian-smoothed histograms, and vertical dashed lines 
mark the corresponding sample means. The parameters are 
$\beta=3/2$ and $\theta=0$ for the coherent input, $\alpha=1$ 
and $\varphi=\pi/2$ for the final MPACS, and 
$\lambda=2gt=\pi/25$ for the single-cycle coupling.
    }    \label{fig:ramsey_mpacs}
\end{figure}

We simulated $10^4$ Ramsey measurement trajectories using the exact Kraus operators in Eq.~\eqref{eq:two_mode_ramsey_M}, keeping the input phase and single-cycle coupling strength fixed. For each sequence length $N$, the two-mode state conditioned on the Ramsey measurement record is used to sample the success or failure of the final MPACS projection for each photon-addition number $k$. For each sequence length $N$, we quantify the conditional mean shift by subtracting the mean of the complete measurement ensemble from that of the successfully postselected records. The unconditioned mean remained close to $0.258$ at both displayed
sequence lengths. At $N=50$ [Fig.~\ref{fig:ramsey_mpacs}\textcolor{blue}{(a)}],
the mean shifts for $k=0,1,2$ were $-0.080$, $+0.028$, and $+0.119$,
respectively. 
At $N=500$
[Fig.~\ref{fig:ramsey_mpacs}\textcolor{blue}{(b)}], the unconditioned histogram exhibited
several peaks, and the $k=2$ projection still gave the largest positive
mean shift, $+0.112$. For this projection, the fraction of retained
records fell from $10.76\%$ at $N=50$ to $5.55\%$ at $N=500$.

Overall, the simulations demonstrate that final MPACS postselection modifies the mean Ramsey measurement record associated with the total photon number of the two modes. Successful final MPACS postselection reweights the distribution of $X$ according to the record-dependent postselection probability. Since all $\hat M_\mu$ are functions of the same observable $\hat A$, the single-step Kraus operators commute. Thus, measurement sequences with the same number $q$ of positive outcomes have identical conditional operators. 
For each count $q$, we take the squared modulus of the final-projection amplitude for one record, multiply it by the number of records $\binom{N}{q}$, and normalize over all counts $q$, as in Eq. (S26).

\section{Conclusion and outlook}\label{sec:conclusion}

In summary, we have investigated two complementary roles of MPACSs in postselected quantum measurements: as nonclassical optical pointers in PVNMs and as final postselected states in sequential two-mode RIMs. In the PVNM scheme, near-orthogonal auxiliary postselection, combined with suitable interaction strengths, can enhance Hillery-type ASS and integrated Wigner negativity. The latter enhancement arises from coherence between the conditional displacement branches rather than an ordinary phase-space displacement alone, and can persist under finite photon loss, although the deepest negative Wigner peak may exhibit greater initial sensitivity to attenuation. PVNMs also enable conditional control of intermode entanglement, exhibiting nonmonotonic behavior with interaction strength and allowing both enhancement and suppression depending on the photon-addition number, coherent amplitude, and auxiliary-state phase. In the two-mode Ramsey scheme, final MPACS postselection reshapes the total-photon-number measurement-record distributions, producing conditional mean shifts depending on $k$ and $N$. Different MPACS projections can yield shifts of opposite signs relative to the unconditioned mean. The photon-number WV characterizes the leading conditional response in the weak-measurement regime, while exact finite-sequence Kraus operators account for accumulated measurement backaction. Together, these results establish MPACSs as resources for controlling both nonclassical pointer properties and postselected measurement statistics.

The two measurement schemes require distinct experimental implementations. For PVNMs, MPACS pointers could be prepared in traveling-wave optics by combining cat-state generation with heralded multiphoton addition. Previous experiments have demonstrated optical cat states with amplitudes around $1.63$, fidelities exceeding $60\%$, and kilohertz generation rates \cite{Simon2024PRL}. Photon-addition-based cat generation has achieved trigger rates above $2.3\times10^5$ counts/s and amplitudes around $1.77$ \cite{PhysRevA.110.023703}, while one-to-three photon-added coherent states have been prepared with fidelities exceeding $90\%$ at a $76$\,MHz repetition rate \cite{Fadrny2024NPJ}. These results support the low-order photon-addition operations considered here, while the nonclassical properties of MPACSs have also been investigated theoretically \cite{Santiago2026PRA}. Further developments in non-Gaussian state engineering and optical cat-state preparation provide additional experimental and theoretical foundations \cite{6tlg-7qgm,t96h-488y}. Extending these techniques to multimode MPACSs would require phase-coherent mode distribution and heralded photon addition in individual modes. With polarization encoding the auxiliary two-level systems, the PVNM interaction requires coherent auxiliary-dependent displacements $\hat{D}_\ell(\pm s_\ell/2)$, followed by auxiliary postselection. Controllable optical displacements can be realized by interfering the signal with a phase-locked coherent field on a highly transmissive beam splitter, as demonstrated using a $99{:}1$ intensity splitting ratio \cite{DiMario2022NPJ}. Related conditional-displacement and auxiliary-control techniques have been demonstrated in superconducting cavities \cite{Eickbusch2022NatPhys, Ding2025NatCommun} and trapped-ion motion \cite{Fluhmann2019Nature, Saner2026}, although implementing the required conditional interaction in traveling-wave optics remains an additional challenge. By varying the interaction strength and auxiliary pre- and postselection parameters, the resulting conditional response could be investigated. Following successful postselection, balanced homodyne tomography could reconstruct the Wigner function \cite{Kawasaki2024NatCommun, Caron2026PRX} and provide the higher-order moments required to evaluate Hillery-type ASS \cite{Prakash2010IJMPB, Santiago2026PRA}. For multimode MPACSs, joint homodyne tomography could further characterize intermode correlations and entanglement properties investigated in Fig.~\ref{fig:entanglement}. At matched optical transmission, comparing the integrated Wigner negativity of the postselected pointer with that of the initial state would test the predicted conditional enhancement under photon loss (Table~\ref{tab:photon-loss-results}), while $P_{\rm s}$ quantifies the corresponding auxiliary-postselection probability.

For the sequential two-mode Ramsey scheme, a possible implementation uses two cavity modes dispersively coupled to a common ancilla qubit, as supported by experimental demonstrations of joint photon-number-parity measurements in two cavities \cite{WangEtAl2016TwoBoxes}. Equal integrated couplings to the two modes realize the total-photon-number interaction $\hat A$ considered in the theoretical model. Starting from the two-mode coherent state $|\psi_i\rangle$, each Ramsey cycle involves ancilla preparation, interaction, binary readout, and reset, while retaining the measurement-conditioned two-mode state. After the final Ramsey cycle, single-shot heralding would require a calibrated binary measurement whose accepted outcome approximates the projector $|\psi_f^{(k)}\rangle\langle\psi_f^{(k)}|$. An ensemble test could instead group repeated preparations by their Ramsey count $q$ and reconstruct the corresponding two-mode state $\rho_q$. Its overlap $p(f_k|q)=\langle\psi_f^{(k)}|\rho_q|\psi_f^{(k)}\rangle$, combined with the measured count frequency $p_{\mathrm{no}}(q)$, would give the joint probability $J_k(q)=p_{\mathrm{no}}(q)p(f_k|q)$ for comparison with Fig.~\ref{fig:ramsey_mpacs}. As a possible extension, a photon-number-difference measurement could be implemented using equal-magnitude integrated couplings with opposite signs, for example through mode-selective interaction windows and an ancilla echo. This setting could distinguish Fock components with identical total photon numbers, such as $|4,2\rangle$ and $|2,4\rangle$. Controlling their relative phase and comparing the results with a dephased-input ensemble at fixed Fock populations would further test coherence within a degenerate total-photon-number sector.

Beyond experimental verification, conditional MPACS engineering may offer resources for continuous-variable quantum information processing. In particular, optical Gottesman--Kitaev--Preskill state preparation from cat-state inputs provides a potential application \cite{ShangYu2026}. Comparing postselected and unprocessed inputs at matched transmission could assess both the fidelity to the target grid state and the overall heralded preparation rate. The principal experimental limitations include multiphoton-heralding efficiency, postselection loss, optical attenuation, phase instability, accumulated ancilla errors, and imperfect final-state projection. Future work will extend the loss analysis and examine the effects of finite detection efficiency \cite{Checchinato2025PRR}, phase fluctuations \cite{Genoni2011PRL}, and imperfect bosonic readout \cite{Hann2018PRA} to further assess the robustness and experimental feasibility of the proposed schemes.

\section{Methods}\label{sec:methods}
Symbolic and numerical calculations and data visualization were performed with Wolfram Mathematica 15.0 and the Wolfram Quantum Framework under institutional licenses from the University of Chinese Academy of Sciences and Wolfram Research South America; all results were cross-verified for numerical consistency.

\begin{acknowledgments}
This work was supported by the National Key Research and Development Program of China (Grant Nos. 2023YFB3611200, 2023YFB3609900), the National Natural Science Foundation of China (Grant Nos. 62474174, 62174157), the National Science and Technology Major Project (Grant No. 2025ZD0616200), Shenzhen Science and Technology Program (Grant No. JCYJ20241202123733043), the Science and Technology Project of Tianjin (Grant No. 24YFYSHZ00250).
\end{acknowledgments}

\section*{Data Availability}
The data and code supporting the findings of this article are
publicly available in Ref. \cite{Yuanbek2026GitHub}.

\FloatBarrier
\bibliography{references}

\end{document}


\title{Supplemental material for roles of multiphoton-added cat states in postselected quantum measurements}

\author{Janarbek Yuanbek}
\thanks{These authors contributed equally to this work.}
\affiliation{Research and Development Center for Wide Bandgap Semiconductors, Institute of Semiconductors, Chinese Academy of Sciences, Beijing 100083, China}
\affiliation{State Key Laboratory of Semiconductor Physics and Chip Technologies, Institute of Semiconductors, Chinese Academy of Sciences, Beijing 100083, China}
\affiliation{Center of Materials Science and Opto-Electronic Technology, University of Chinese Academy of Sciences, Beijing 100049, China}

\author{Bruno Tenorio}
\thanks{These authors contributed equally to this work.}
\affiliation{Wolfram Research South America, Lima 15076, Peru}
\affiliation{Departamento de Ciencias, Sección Física, Pontificia Universidad Católica del Perú, Lima 15088, Perú}

\author{Zelalem Abebe Bekele}
\thanks{These authors contributed equally to this work.}
\affiliation{State Key Laboratory of Semiconductor Physics and Chip Technologies, Institute of Semiconductors, Chinese Academy of Sciences, Beijing 100083, China}

\author{Zhi-qiang Liu}
\email{Corresponding author:lzq@semi.ac.cn}
\affiliation{Research and Development Center for Wide Bandgap Semiconductors, Institute of Semiconductors, Chinese Academy of Sciences, Beijing 100083, China}
\affiliation{Center of Materials Science and Opto-Electronic Technology, University of Chinese Academy of Sciences, Beijing 100049, China}

\begin{abstract}

This Supplemental Material gives the derivations and numerical details
supporting the main text. We derive the auxiliary-qubit postselection
probability, compare Wigner distributions for the even and odd cat
phases, and report integrated Wigner negativities, control calculations,
and numerical convergence checks. For the two-mode Ramsey protocol, we derive the
exact joint record probabilities, conditional moments,
and weak-value response, and provide numerical
benchmarks for the trajectory-sampling procedure.
\end{abstract}

\maketitle

\tableofcontents

\section{Postselection success probability}
\label{sec:si_success_probability}

We first derive the joint probability that all auxiliary qubits satisfy their prescribed postselections. We use the optical pointer and local conditional operators defined in the main text. The normalized input state is
\begin{equation}
|\phi\rangle
=\mathbb N_{m,k}^{-1/2}
\prod_{j=1}^{m}(\hat a_j^\dagger)^k
\left(
|\alpha\rangle^{\otimes m}
+e^{i\varphi}|-\alpha\rangle^{\otimes m}
\right),
\label{eq:si_input}
\end{equation}
with normalization
\begin{equation}\label{eq:si_normalization}
    \mathbb N_{m,k}
=2(k!)^m\left[
L_k(-|\alpha|^2)^m
+e^{-2m|\alpha|^2}\cos\varphi\,L_k(|\alpha|^2)^m
\right].
\end{equation}
Normalization requires $\mathbb N_{m,k}>0$. The coherent amplitude is parameterized as $\alpha=r e^{i\phi}$. Here, $m$ is the number of optical modes and $k$ is the number of photons added to each mode. The relative phase $\varphi$ enters the coefficient $e^{i\varphi}$ between the two cat components, consistent with the main-text definition.
For each auxiliary--mode pair, the conditional operator defined in the main text is
\begin{equation}
\hat K_\ell
=\frac{\langle\psi_f^\ell|\psi_i^\ell\rangle}{2}
\left[
\eta_+\hat D_\ell\!\left(\frac{s_\ell}{2}\right)
+\eta_-\hat D_\ell\!\left(-\frac{s_\ell}{2}\right)
\right],
\label{eq:si_K}
\end{equation}
where $\eta_\pm=1\pm A_w$. Using
$\hat D_\ell^\dagger(s_\ell/2)=\hat D_\ell(-s_\ell/2)$ gives
\begin{equation}
\hat K_\ell^\dagger\hat K_\ell
=\frac{|\langle\psi_f^\ell|\psi_i^\ell\rangle|^2}{4}
\left[
(|\eta_+|^2+|\eta_-|^2)\hat D_\ell(0)
+\eta_-^*\eta_+\hat D_\ell(s_\ell)
+\eta_+^*\eta_-\hat D_\ell(-s_\ell)
\right].
\label{eq:si_Kproduct}
\end{equation}
For the auxiliary states specified in the main text, this reduces to
\begin{equation}
\hat K_\ell^\dagger\hat K_\ell
=\frac{\hat D_\ell(0)}{2}
+\frac{\sin\delta_1}{4}
\left[
e^{-i\delta_2}\hat D_\ell(s_\ell)
+e^{i\delta_2}\hat D_\ell(-s_\ell)
\right].
\label{eq:si_Kangles}
\end{equation}
Here, $\hat D_\ell(0)$ is the identity on optical mode $\ell$. Equation~\eqref{eq:si_Kangles} can also be obtained directly from the prepared auxiliary amplitudes. It remains finite for $\langle\psi_f^\ell|\psi_i^\ell\rangle=0$, although the weak-value ratio is undefined at that point.

The joint conditional operator $\hat K=\bigotimes_{\ell=1}^{m}\hat K_\ell$ gives the absolute probability of successful postselection of all auxiliaries:
\begin{equation}
P_s
=\langle\phi|
\hat K^\dagger\hat K
|\phi\rangle
=\left\|\hat K|\phi\rangle\right\|^2.
\label{eq:si_Pnorm}
\end{equation}

Substituting Eq.~\eqref{eq:si_input} and using the local action of $\hat K_\ell$, we obtain
\begin{equation}
P_s=\frac{1}{\mathbb N_{m,k}}\Biggl\{
\prod_{\ell=1}^{m}
\langle\alpha|\hat a_\ell^k\hat K_\ell^\dagger\hat K_\ell
(\hat a_\ell^\dagger)^k|\alpha\rangle
+\prod_{\ell=1}^{m}
\langle-\alpha|\hat a_\ell^k\hat K_\ell^\dagger\hat K_\ell
(\hat a_\ell^\dagger)^k|-\alpha\rangle
+2\operatorname{Re}\!\Biggl[
e^{i\varphi}\prod_{\ell=1}^{m}
\langle\alpha|\hat a_\ell^k\hat K_\ell^\dagger\hat K_\ell
(\hat a_\ell^\dagger)^k|-\alpha\rangle
\Biggr]\Biggr\}.
\label{eq:si_Pbranches}
\end{equation}
Each coherent state in a single-mode matrix element belongs to the corresponding mode $\ell$. The first two products give the contributions from the individual cat components, whereas the third contains their coherence. The joint probability retains these contributions and generally does not factorize into a product of single-mode probabilities.

The required displacement-operator matrix elements are evaluated in the notation of the main text. The diagonal elements are
\begin{equation}
\langle\pm\alpha|\hat a_\ell^k
\hat D_\ell(s_\ell)
(\hat a_\ell^\dagger)^k|\pm\alpha\rangle
=k!e^{-s_\ell^2/2\mp2i s_\ell r\sin\phi}
L_k\!\left(s_\ell^2-r^2\pm2i s_\ell r\sin\phi\right),
\label{eq:si_Ddiagonal}
\end{equation}
and the off-diagonal elements are
\begin{equation}
\langle\pm\alpha|\hat a_\ell^k
\hat D_\ell(s_\ell)
(\hat a_\ell^\dagger)^k|\mp\alpha\rangle
=k!e^{-s_\ell^2/2-2r^2\pm2s_\ell r\cos\phi}
L_k\!\left(r^2+s_\ell^2\mp2s_\ell r\cos\phi\right).
\label{eq:si_Doffdiagonal}
\end{equation}
The upper and lower signs correspond to $|\alpha\rangle$ and $|-\alpha\rangle$, respectively. For $s_\ell=0$, these expressions reduce to the photon-added coherent-state overlaps entering $\mathbb N_{m,k}$.

Combining Eqs.~\eqref{eq:si_Kangles}, \eqref{eq:si_Pbranches}, \eqref{eq:si_Ddiagonal}, and \eqref{eq:si_Doffdiagonal} yields the exact multimode success probability:
\begin{multline}
P_s=\frac{(k!)^m}{2^m\mathbb N_{m,k}}\Biggl\{
\prod_{\ell=1}^{m}\Bigl[
L_k(-r^2)+\sin\delta_1\,\operatorname{Re}\!\Bigl(
e^{-i\delta_2-s_\ell^2/2-2i s_\ell r\sin\phi}
L_k(s_\ell^2-r^2+2i s_\ell r\sin\phi)
\Bigr)\Bigr]
\\[3pt]
+\prod_{\ell=1}^{m}\Bigl[
L_k(-r^2)+\sin\delta_1\,\operatorname{Re}\!\Bigl(
e^{-i\delta_2-s_\ell^2/2+2i s_\ell r\sin\phi}
L_k(s_\ell^2-r^2-2i s_\ell r\sin\phi)
\Bigr)\Bigr]
+2\operatorname{Re}\!\Biggl[
e^{i\varphi}\prod_{\ell=1}^{m}\Biggl(
e^{-2r^2}L_k(r^2)
\\[3pt]
+\frac{\sin\delta_1}{2}e^{-s_\ell^2/2-2r^2}\Bigl[
e^{-i\delta_2+2s_\ell r\cos\phi}
L_k(r^2+s_\ell^2-2s_\ell r\cos\phi)
+e^{i\delta_2-2s_\ell r\cos\phi}
L_k(r^2+s_\ell^2+2s_\ell r\cos\phi)
\Bigr]\Biggr)\Biggr]\Biggr\}.
\label{eq:si_Pexplicit}
\end{multline}
This expression retains the auxiliary projection amplitudes and the coherence between the photon-added cat components at finite coupling. Setting $s_\ell=s$ for every mode gives the equal-coupling result. The photon-added even, Yurke--Stoler, and odd inputs correspond to the relative phase $\varphi$ taking the values $0$, $\pi/2$, and $\pi$, respectively. The same phase must be used in both Eq.~\eqref{eq:si_Pexplicit} and the normalization in Eq.~\eqref{eq:si_normalization}. Both the interference term and the normalization therefore contribute to the phase dependence.

For $m=1$ and $s_1=s$, Eq.~\eqref{eq:si_Kangles} gives
\begin{equation}
\left.P_s\right|_{m=1}
=\frac12\left[1+\sin\delta_1\left(
\cos\delta_2\,\operatorname{Re}
\langle\phi|\hat D_1(s)|\phi\rangle
+\sin\delta_2\,\operatorname{Im}
\langle\phi|\hat D_1(s)|\phi\rangle
\right)\right].
\label{eq:si_Psingle}
\end{equation}
When the auxiliary overlap is nonzero, this result can equivalently be expressed in terms of the main-text weak value:
\begin{equation}
\left.P_s\right|_{m=1}
=\frac{|\langle\psi_f^1|\psi_i^1\rangle|^2}{2}\Bigl[
1+|A_w|^2
+(1-|A_w|^2)\operatorname{Re}\langle\phi|\hat D_1(s)|\phi\rangle
-2\operatorname{Im}(A_w)\operatorname{Im}\langle\phi|\hat D_1(s)|\phi\rangle
\Bigr].
\label{eq:si_Pweakvalue}
\end{equation}

In the zero-coupling limit, $\hat K_\ell=\langle\psi_f^\ell|\psi_i^\ell\rangle\hat D_\ell(0)$, and the joint probability reduces to
\begin{equation}
\left.P_s\right|_{s_1=\cdots=s_m=0}
=\prod_{\ell=1}^{m}
|\langle\psi_f^\ell|\psi_i^\ell\rangle|^2
=\left(\frac{1+\sin\delta_1\cos\delta_2}{2}\right)^m.
\label{eq:si_zero}
\end{equation}
For fixed finite $r,k,m$, the nonzero-displacement matrix elements in Eqs.~\eqref{eq:si_Ddiagonal} and \eqref{eq:si_Doffdiagonal} vanish as $|s_\ell|\to\infty$ for all modes. Hence,
\begin{equation}
P_s\longrightarrow 2^{-m}.
\label{eq:si_strong}
\end{equation}
Equation~\eqref{eq:si_Pnorm} ensures $0\leq P_s\leq1$. As in the main text, this probability is conditional on an already prepared, normalized MPACS and includes all auxiliary postselections. State-preparation and detection efficiencies are not included in $P_s$.


For the single-mode Wigner calculations in Sec.~\ref{sec:si_wigner_phases}, the auxiliary is prepared in $|\psi_i^1\rangle=\cos(\delta_2/2)|H\rangle+e^{i\delta_1}\sin(\delta_2/2)|V\rangle$ and postselected onto $|\psi_f^1\rangle=|H\rangle$ after coupling through $\hat\sigma_x$. Under this auxiliary preparation convention, the numerical success probability is
\begin{equation}
P_s=\frac12\Bigl[
1+\cos\delta_2\,\operatorname{Re}\langle\phi|\hat D_1(s)|\phi\rangle
-\sin\delta_2\sin\delta_1\,\operatorname{Im}\langle\phi|\hat D_1(s)|\phi\rangle
\Bigr].
\label{eq:si_numerical_convention}
\end{equation}


At $s=0$, Eq.~\eqref{eq:si_numerical_convention} reduces to $P_s=\cos^2(\delta_2/2)$.

\section{Wigner distributions for even and odd cat-state phases}
\label{sec:si_wigner_phases}

\begin{figure}[t]
\centering
\includegraphics[width=0.48\linewidth]{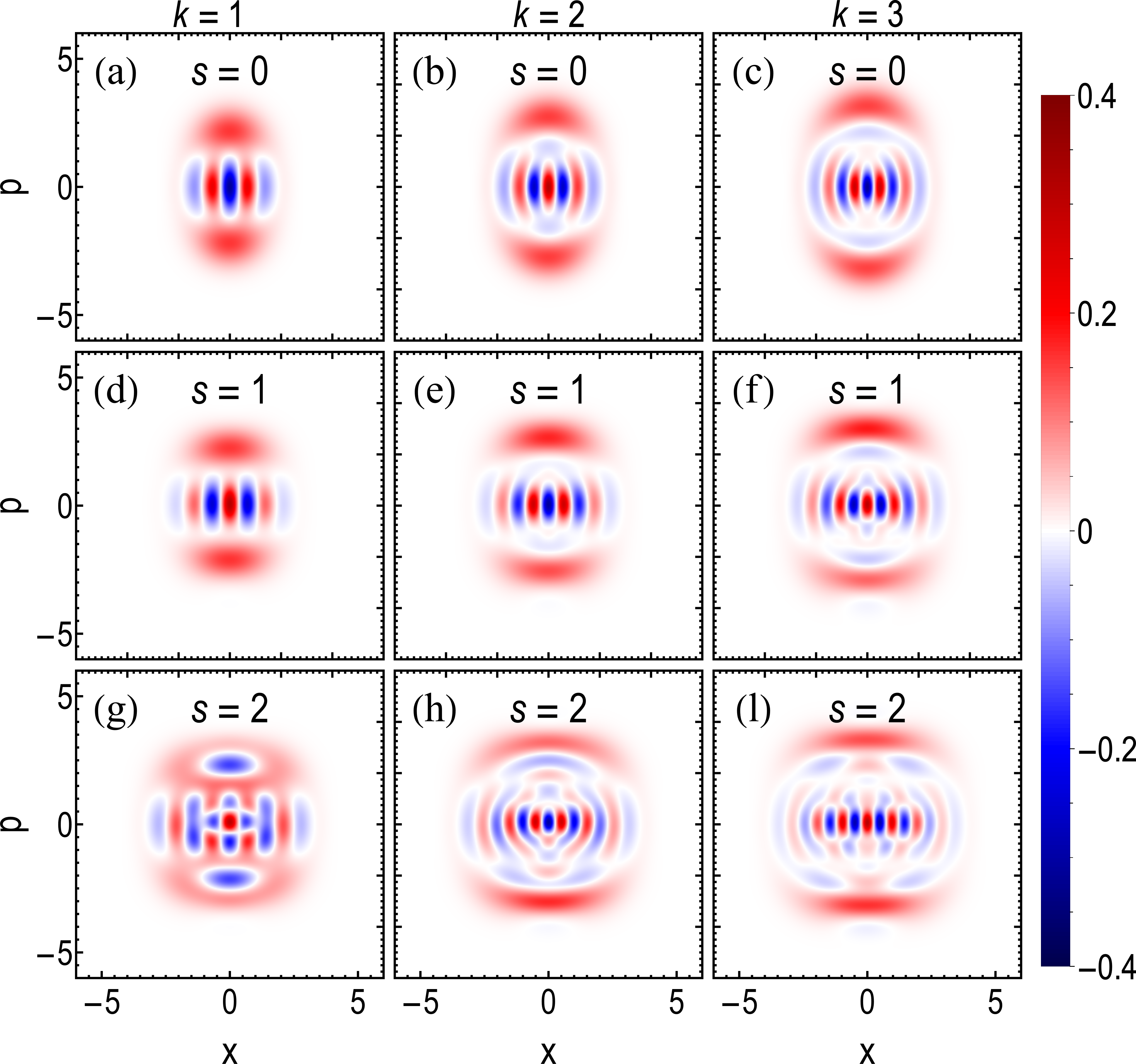}
\includegraphics[width=0.48\linewidth]{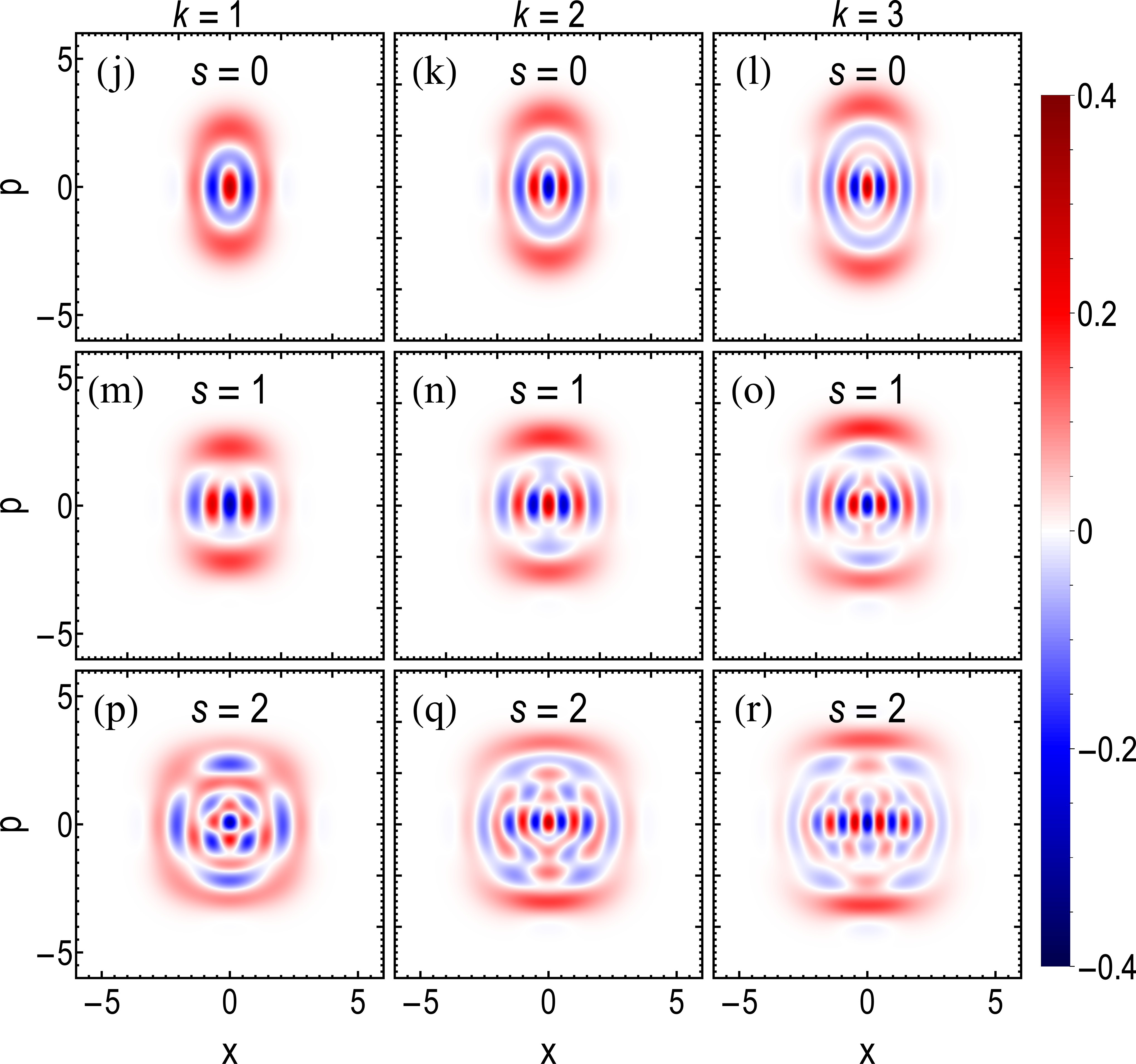}
\caption{Wigner quasiprobability distributions of the postselected photon-added even cat state (left, $\varphi=0$) and odd cat state (right, $\varphi=\pi$). In each group, rows correspond to $s=0,1,2$ and columns to $k=1,2,3$. Here, $m=r=1$, $\phi=\delta_1=\pi/2$, and $\delta_2=8\pi/9$. The displayed axes $x$ and $p$ correspond to $Q$ and $-P$, respectively, in the convention of Sec.~\ref{sec:si_integrated_wigner_negativity}. The common color scale represents the normalized Wigner density $W(Q/\sqrt{2},P/\sqrt{2})/2$.}
\label{SI+Fig.3}
\end{figure}

Figure~\ref{SI+Fig.3} compares the postselected Wigner distributions of photon-added even ($\varphi=0$) and odd ($\varphi=\pi$) cat states, for comparison with the main-text Yurke--Stoler case ($\varphi=\pi/2$). Here, $\varphi$ is the relative phase in Eq.~\eqref{eq:si_input}, and the coherent-amplitude phase is fixed at $\phi=\pi/2$. The phase labels therefore follow the analytical input-state convention. The calculations use a single optical mode ($m=1$) and the numerical auxiliary preparation specified before Eq.~\eqref{eq:si_numerical_convention}. In each group, the interaction strength increases from $s=0$ to $2$ down the rows, while the photon-addition order increases from $k=1$ to $3$ across the columns. The remaining parameters and color scale are identical in the two groups.

At $s=0$, the conditional pointer coincides with the initial photon-added cat state. Its phase-space structure therefore reflects the parity of that input. Each added photon reverses the parity: for $\varphi=0$, the Wigner value at the origin is successively negative, positive, and negative for $k=1,2,3$, with the opposite signs for $\varphi=\pi$. The labels ``even'' and ``odd'' thus refer to the underlying cat state before photon addition. Increasing $k$ also introduces further alternating positive and negative structures around the central interference region.

At finite coupling, postselection coherently combines oppositely displaced components and reshapes their phase-space interference. For $s=1$, the central fringes are reorganized for both cat-state phases; for $s=2$, additional positive and negative patches appear near the central region and outer lobes. Photon addition further modifies these structures. Although $\varphi=0$ and $\varphi=\pi$ retain distinct sign patterns, both show the redistribution of fringes and negative regions also observed for the Yurke--Stoler input. Within the parameters shown, the cat-state phase changes the detailed pattern while preserving this qualitative response to increasing $s$ and $k$. The quantitative negativity analysis in Sec.~\ref{sec:si_integrated_wigner_negativity} uses the main-text auxiliary preparation.

\section{Integrated Wigner negativity and controls}
\label{sec:si_integrated_wigner_negativity}

Returning to the optical pointer, we quantify the postselection-induced changes in phase-space nonclassicality using the integrated Wigner negativity. At the same interaction strength, we compare the conditional output with the input, an ordinary displacement of the input, and the output obtained by discarding the auxiliary outcome. These comparisons test whether the conditional output has greater integrated Wigner negativity than the input.

For a normalized state $\rho$ with a normalized Wigner function $W_\rho(x,p)$, the integrated negativity is
\begin{equation}
\mathcal N_W(\rho)
=\frac12\left[\iint_{\mathbb R^2}|W_\rho(x,p)|\,dx\,dp-1\right]
=-\iint_{W_\rho<0}W_\rho(x,p)\,dx\,dp.
\label{eq:si_wigner_negativity}
\end{equation}
In the main-text notation, the normalized input and conditional output are $\rho_{\mathrm{in}}=|\phi\rangle\langle\phi|$ and $\rho_{\mathrm{out}}=|\Phi\rangle\langle\Phi|$, respectively. Letting $\mathcal N_W^{\mathrm{in}}=\mathcal N_W(\rho_{\mathrm{in}})$ and $\mathcal N_W^{\mathrm{out}}=\mathcal N_W(\rho_{\mathrm{out}})$, we define the conditional gain as
\begin{equation}
\Delta\mathcal N_W
=\mathcal N_W^{\mathrm{out}}-\mathcal N_W^{\mathrm{in}}.
\label{eq:si_wigner_negativity_gain}
\end{equation}
A positive increment $\Delta\mathcal N_W>0$ indicates enhanced integrated Wigner negativity relative to the input, as defined in the main text.

Using the Wigner-function definition in main-text Eq.~(9), the Wigner function $W(x,p)$ in coordinates $(x,p)$ is written for a density operator $\rho$ as
\begin{equation}
W_\rho(x,p)
=\frac2\pi\operatorname{Tr}\!\left[\rho\hat D(x+ip)\hat\Pi\hat D^\dagger(x+ip)\right].
\label{eq:si_wigner_coordinates}
\end{equation}
Here, $\hat\Pi=(-1)^{\hat a^\dagger\hat a}$ is the photon-number parity operator. In particular, $W_{\rho_{\mathrm{out}}}(x,p)=W(x,p)$, and the vacuum density is $W_{\mathrm{vac}}(x,p)=(2/\pi)e^{-2x^2-2p^2}$. For numerical integration, we introduce $Q=\sqrt2x$ and $P=\sqrt2p$, so that $dQ\,dP=2\,dx\,dp$. The normalized density integrated against $dQ\,dP$ is therefore $W_\rho(Q/\sqrt2,P/\sqrt2)/2$. This change of variables leaves Eq.~\eqref{eq:si_wigner_negativity} invariant. All numerical windows, spacings, and test points below are specified in $(Q, P)$.

The displacement control is $\rho_D=\hat D(s/2)\rho_{\mathrm{in}}\hat D^\dagger(s/2)$. Since an ordinary displacement preserves the integrated negativity, $\mathcal N_W(\rho_D)=\mathcal N_W^{\mathrm{in}}$. Discarding the auxiliary readout instead produces a mixture of the two displaced inputs. For the main-text auxiliary preparation, their weights are $\cos^2(\delta_1/2)$ and $\sin^2(\delta_1/2)$. Defining $\mathcal N_W^{\mathrm{un}}=\mathcal N_W(\rho_{\mathrm{un}})$, we obtain
\begin{align}\label{eq:si_wigner_ignored_outcome-1}
\rho_{\mathrm{un}}
&=\cos^2(\delta_1/2)\hat D(s/2)\rho_{\mathrm{in}}\hat D^\dagger(s/2)+\sin^2(\delta_1/2)\hat D(-s/2)\rho_{\mathrm{in}}\hat D^\dagger(-s/2),
\end{align}
and, 
\begin{align}\label{eq:si_wigner_ignored_outcome}
\mathcal N_W^{\mathrm{un}}&\leq\mathcal N_W^{\mathrm{in}}.
\end{align}

For the quantitative comparison, we use the single-mode Yurke--Stoler setting of main-text Fig.~4, with $m=r=1$, $\varphi=\phi=\delta_1=\pi/2$, and $\delta_2=8\pi/9$, giving $\alpha=r e^{i\phi}=i$. Here, $\varphi$ is the cat-state relative phase and $\phi$ is the coherent-amplitude phase. The photon-addition orders are $k=0,1,2,3$, and the
interaction strengths are $s=0,1,2$. The normalized
input is
$|\phi\rangle=(\hat{a}^{\dagger})^k
(|i\rangle+i|-i\rangle)/\sqrt{\mathcal{N}_{1,k}}$,
with $\mathcal{N}_{1,0}=2$, $\mathcal{N}_{1,1}=4$,
$\mathcal{N}_{1,2}=14$, and $\mathcal{N}_{1,3}=68$.

The auxiliary preparation and postselection follow the main text and differ from the convention used for the phase comparisons in Sec.~\ref{sec:si_wigner_phases}. Explicitly, $|\psi_i^{1,x}\rangle=c_{1,+}|H\rangle+c_{1,-}|V\rangle$, where $c_{1,\pm}=[\cos(\delta_1/2)\pm e^{i\delta_2}\sin(\delta_1/2)]/\sqrt2$. The interaction is through $\hat\sigma_x$, followed by postselection onto $|\psi_f^{1,x}\rangle=|H\rangle$. In the single-mode limit, $s_1=s$ and $\hat K=\hat K_1$; the mode indices on $\hat a_1$ and $\hat D_1$ are suppressed, as in the main-text Wigner function. The exact conditional operator is
\begin{equation}
\hat K_1=\frac12\left[\hat D(s/2)+e^{i8\pi/9}\hat D(-s/2)\right].
\label{eq:si_wigner_conditional_map}
\end{equation}
No weak-coupling expansion is used. Upon successful postselection, the normalized output is $|\Phi\rangle=\hat K_1|\phi\rangle/\sqrt{P_s}$, with success probability $P_s=\langle\phi|\hat K_1^\dagger\hat K_1|\phi\rangle$. Because $\delta_1=\pi/2$, both weights in Eq.~\eqref{eq:si_wigner_ignored_outcome-1} equal $1/2$. The probabilities $P_s$ include the auxiliary projection amplitudes and are conditional on an already prepared MPACS. Input-state preparation efficiencies are separate.

Table~\ref{tab:si_integrated_wigner_negativity} lists the integrated Wigner negativities
of the input, conditional output, and output obtained
by discarding the auxiliary outcome, together with
the auxiliary success probabilities. At $s=2$,
all four tested values of $k$ exhibit enhanced
integrated Wigner negativity. At $s=1$, the negativity
changes negligibly for $k=1$, whereas it decreases
by approximately $7.22\%$ and $1.94\%$ for $k=2$
and $3$, respectively. In both cases, the conditional
output has greater negativity than the unconditioned
output, but smaller negativity than the input.
At $s=2$, the negativity gain varies nonmonotonically
with $k$, reaching its maximum among the tested
values at $k=1$. The enhancement therefore depends
on the parameters and is conditional on successful
postselection.

\begin{table}[b]
\centering
\renewcommand{\thetable}{S\arabic{table}}
\renewcommand{\arraystretch}{1.08}
\caption{Integrated Wigner negativities and auxiliary postselection probabilities for main-text Fig.~4. The superscript $\mathrm{un}$ denotes the output obtained by discarding the auxiliary outcome. The displacement control has the same negativity as the input. Increments are calculated before rounding.}
\label{tab:si_integrated_wigner_negativity}
\begin{tabular*}{\linewidth}{@{\extracolsep{\fill}}ccrrrrr@{}}
\toprule
$k$ & $s$ & $\mathcal N_W^{\mathrm{in}}$ & $\mathcal N_W^{\mathrm{out}}$ & $\Delta\mathcal N_W$ & $P_s$ & $\mathcal N_W^{\mathrm{un}}$ \\
\midrule
0 & 0 & 0.15277 & 0.15277 & 0 & 0.03015 & 0.15277 \\
0 & 1 & 0.15277 & 0.26091 & +0.10813 & 0.61859 & 0.10020 \\
0 & 2 & 0.15277 & 0.35078 & +0.19801 & 0.54156 & 0.14614 \\
1 & 0 & 0.31890 & 0.31890 & 0 & 0.03015 & 0.31890 \\
1 & 1 & 0.31890 & 0.31893 & $+2.2\times10^{-5}$ & 0.81842 & 0.28469 \\
1 & 2 & 0.31890 & 0.60665 & +0.28775 & 0.36219 & 0.31489 \\
2 & 0 & 0.40472 & 0.40472 & 0 & 0.03015 & 0.40472 \\
2 & 1 & 0.40472 & 0.37550 & -0.02922 & 0.76226 & 0.30854 \\
2 & 2 & 0.40472 & 0.60246 & +0.19774 & 0.45406 & 0.33246 \\
3 & 0 & 0.45545 & 0.45545 & 0        & 0.03015 & 0.45545 \\
3 & 1 & 0.45545 & 0.44662 & -0.00883 & 0.60876 & 0.27716 \\
3 & 2 & 0.45545 & 0.54106 & +0.08561 & 0.64887 & 0.39845 \\
\bottomrule
\end{tabular*}
\end{table}
\FloatBarrier

We evaluated the Wigner functions $W_\rho(x,p)$ analytically using the displaced photon-added coherent-state components. The integrals were evaluated numerically on $[-8,8]^2$, with equal spacings $h=1/640$ and $10241$ points per axis. The signed, absolute-value, and negative-part integrals were calculated separately, without renormalizing within the finite integration window. Refining $h$ from $1/320$ to $1/640$ changed $\mathcal N_W$ by at most $7.7\times10^{-7}$ across the nine parameter settings for the input, conditional output, and output with the auxiliary outcome discarded. The corresponding output-minus-input increments changed by at most $8.7\times10^{-7}$. The maximum normalization error on the final grid was $8.9\times10^{-16}$, and changing the numerical integration rule changed the negativities by less than $7.4\times10^{-8}$.

We tested convergence with the integration window independently at $h=0.00625$. Increasing the half-width from $L=5$ to $L=7$ reduced the largest normalization error from $8.5\times10^{-5}$ to $2.3\times10^{-12}$. Relative to $L=8$ at the same spacing, the corresponding maximum changes in negativity were $4.5\times10^{-5}$ and $1.2\times10^{-12}$. The estimated contribution to the integral of $|W_\rho(Q/\sqrt2,P/\sqrt2)|/2$ from outside $[-8,8]^2$ is bounded by $8.6\times10^{-12}$. This estimate concerns the finite integration window; the effect of the grid spacing is checked separately. The difference between the input and displaced-input negativities on the final grid was below $1.2\times10^{-7}$.

As a further numerical check, we calculated the Wigner function using $60,80,120$ photon-number states at the five phase-space points $(0,0)$, $(0.25,-0.7)$, $(1.1,0.9)$, $(-2,1.4)$, and $(2.7,-1.8)$ for all parameter settings and all three states. These results were compared with the analytical values of $W_\rho(Q/\sqrt2,P/\sqrt2)/2$. The maximum difference was $3.7\times10^{-16}$, and the success probabilities agreed within $5.6\times10^{-16}$.

\FloatBarrier

\textbf{Dephased control for the same auxiliary outcome.}
For the $\hat\sigma_x$ implementation of Eq.~\eqref{eq:si_wigner_conditional_map}, we dephase the auxiliary in the coupling eigenbasis after the interaction and retain the same $|H\rangle$ outcome as in the coherent protocol. The probability of obtaining $|H\rangle$ from either coupling eigenstate is $1/2$. The projection therefore multiplies both diagonal contributions in Eq.~\eqref{eq:si_wigner_ignored_outcome-1} by $1/2$, giving the unnormalized accepted state $\rho_{\mathrm{un}}/2$. Its trace gives the acceptance probability $1/2$, and its normalized form is $\rho_{\mathrm{un}}$. Thus, the $\mathcal N_W^{\mathrm{un}}$ column of Table~\ref{tab:si_integrated_wigner_negativity} also gives the negativity of the accepted state in the dephased control.

\textbf{Interference contribution.}
Expanding $\hat K_1\rho_{\mathrm{in}}\hat K_1^\dagger$ using Eq.~\eqref{eq:si_wigner_conditional_map} gives the diagonal contribution $\rho_{\mathrm{un}}/2$ and two cross terms. The first cross term is $e^{-i\delta_2}\hat D(s/2)\rho_{\mathrm{in}}\hat D(s/2)/4$, and the second is its Hermitian conjugate. To evaluate the Wigner transform of the first cross term, we use Eq.~\eqref{eq:si_wigner_coordinates} with $\beta=x+ip$. Cyclicity of the trace and the parity relation $\hat\Pi\hat D(s/2)=\hat D(-s/2)\hat\Pi$ give the displacement product
\[
\hat D(s/2)\hat D(2\beta)\hat D(-s/2)=e^{-2isp}\hat D(2\beta).
\]
The first cross term therefore contributes $e^{-i(2sp+\delta_2)}W_{\mathrm{in}}(x,p)/4$. Adding its complex conjugate gives the cosine term in the main text. Figure~4 uses the dimensionless coordinates $Q=\sqrt{2}\,x$ and $P=\sqrt{2}\,p$, with positive $P$ plotted upwards. The density in these coordinates is $W_\rho^{(Q,P)}(Q,P)=W_\rho(Q/\sqrt{2},P/\sqrt{2})/2$, so that its integral over $dQ\,dP$ is unity.

\textbf{Negative volume per prepared input.}
For a selected outcome with acceptance probability $P_{\mathrm{acc}}$, the negative volume of its unnormalized Wigner function is $P_{\mathrm{acc}}\mathcal N_W$, by the negative-part expression in Eq.~\eqref{eq:si_wigner_negativity}. At $k=1$ and $s=2$, coherent postselection gives $P_s\mathcal N_W^{\mathrm{out}}=0.21972$, whereas the dephased control gives $\mathcal N_W^{\mathrm{un}}/2=0.15744$. This comparison accounts for the different acceptance probabilities of the same auxiliary outcome per prepared MPACS. The gain relative to the input depends on the measurement setting. For example, at $k=2$ and $s=1$, the output in
Fig.~4\textcolor{blue}{(e)} has lower integrated negativity than
its input in Fig.~4\textcolor{blue}{(b)}, with
$\Delta\mathcal{N}_W=-0.02922$ (Table~\ref{tab:si_integrated_wigner_negativity}).

\textbf{Partial auxiliary dephasing.}
We vary the retained coherence by applying a relative $\pi$ phase flip between the auxiliary coupling eigenstates with probability $(1-V)/2$ after the interaction and averaging over the flip. Here $V=1$ is the coherent protocol and $V=0$ is the fully dephased control. The cross terms are multiplied by $V$, giving $P(V)=(1-V)/2+VP_s$. We divide the unnormalized Wigner function by $P(V)$ before evaluating the negative volume in Eq.~\eqref{eq:si_wigner_negativity}. For $k=1$ and $s=2$, the accepted-state negativity reaches the input value at $V_{\mathrm c}\simeq0.473$, with $P(V_{\mathrm c})\simeq0.435$, and exceeds it for larger $V$ in this model.

\section{Finite-sequence Ramsey statistics with two-mode MPACS postselection}
\label{sec:si_sequential_measurements}
\addtocontents{toc}{\protect\vspace{-6pt}}

\paragraph{Single-cycle Ramsey instrument.}
With $\hbar=1$, the interaction in Eq.~(12) of the main text is
$\hat H(t)=\sigma_z\otimes[g_1(t)\hat n_1+g_2(t)\hat n_2]$.
For $\int_{\rm cycle}g_j(t)\,dt=\lambda/2$ in both modes, the propagator
is $\hat U=\exp[-i(\lambda/2)\sigma_z\otimes\hat A]$, where
$\hat A=\hat n_1+\hat n_2$. The auxiliary qubit is prepared in
$|+x\rangle=(|0\rangle+|1\rangle)/\sqrt{2}$ and read out in the basis
$|\mu_y\rangle=(|0\rangle+i\mu|1\rangle)/\sqrt{2}$, with $\mu=\pm1$.
Writing $\hat x=\lambda\hat A/2$, we obtain
\begin{equation*}
 \langle\mu_y|\hat U|+x\rangle
 =\frac{e^{-i\hat x}-i\mu e^{i\hat x}}{2}
 =e^{-i\mu\pi/4}\frac{\cos\hat x+\mu\sin\hat x}{\sqrt{2}}.
\end{equation*}
Removing the outcome-dependent global phase gives $\hat M_\mu$ in
Eq.~(13) of the main text. Its effect is
$\hat M_\mu^\dagger\hat M_\mu=[\hat I+\mu\sin(\lambda\hat A)]/2$.
For a cavity state $\rho$, outcome $\mu$ has probability
$p(\mu|\rho)=\operatorname{Tr}(\hat M_\mu\rho\hat M_\mu^\dagger)$ and
updates the cavity state to $\hat M_\mu\rho\hat M_\mu^\dagger/p(\mu|\rho)$.
Each cycle uses a freshly prepared auxiliary qubit and the cavity
state from the preceding cycle. A record with $q$ positive outcomes
has operator $K(q)=\hat M_+^q\hat M_-^{N-q}=\sum_n K_n(q)\hat P_n$,
where $\hat P_n$ projects onto total photon number $n$. The joint
MPACS projection follows the final Ramsey cycle.

\paragraph{Unconditioned Ramsey records.}
The Ramsey sequence in Sec.~V of the main text probes the total photon
number $\hat A=\hat n_1+\hat n_2$. Each of the $N$ cycles yields
$\mu=\pm1$. We denote the number of $+1$
outcomes by $q$ and write $X=q/N-1/2$. In a sector of total photon
number $n$, the Kraus operator of Eq.~(13) of the main text has
eigenvalue $u_\mu(n)=[\cos(\lambda n/2)+\mu\sin(\lambda n/2)]/\sqrt{2}$.
The operators commute, so the record eigenvalue
\begin{equation}
K_n(q)=u_+(n)^q u_-(n)^{N-q}
\label{eq:si_two_mode_total_record}
\end{equation}
depends only on $q$. There are $\binom{N}{q}$ records with this count.

For the coherent product input of Eq.~(14) of the main text, the
population of sector $n$ is $w_n=e^{-2\beta^2}(2\beta^2)^n/n!$.
Within this sector, $q$ is binomial with positive-outcome probability
$p_n=[1+\sin(\lambda n)]/2$. Summing over the sectors gives
\begin{align}
p_{\mathrm{no}}(q)
&=\binom{N}{q}\sum_n w_n |K_n(q)|^2,
\label{eq:si_two_mode_total_raw}\\
\langle X\rangle_{\mathrm{no}}
&=\frac12\sum_n w_n\sin(\lambda n).
\label{eq:si_two_mode_total_raw_mean}
\end{align}
The mean is independent of $N$. The contribution of sector $n$ is
centered at $\sin(\lambda n)/2$ and has variance $p_n(1-p_n)/N$,
so several sectors become better resolved as the sequence length
increases.

\paragraph{Final MPACS projection.}
Let $|\psi_f^{(k)}\rangle$ be the fully normalized $m=2$ MPACS in
Eq.~\eqref{eq:si_input}, with $k$ photons added to each mode. If
$\hat P_n$ projects onto the total-number sector $n$, define
$b_n^{(k)}=\langle\psi_f^{(k)}|\hat P_n|\psi_i\rangle$.
Write the input amplitudes as $\gamma_1=\beta e^{-i\theta/2}$ and
$\gamma_2=\beta e^{i\theta/2}$. Varying $\theta$ preserves $w_n$ and,
therefore, the entire unconditioned count distribution. In the MPACS
bra, the creation operators become $a_1^ka_2^k$. For $n\ge 2k$,
$a_1^ka_2^k\hat P_n=\hat P_{n-2k}a_1^ka_2^k$, and applying these
annihilation operators to the coherent input gives the factor
$(\gamma_1\gamma_2)^k=\beta^{2k}$. For $\ell=n-2k$, the positive
coherent branch contains the sum
\begin{equation*}
 \sum_{j=0}^{\ell}
 \frac{(\alpha^*\gamma_1)^j(\alpha^*\gamma_2)^{\ell-j}}{j!(\ell-j)!}
 =\frac{[\alpha^*(\gamma_1+\gamma_2)]^{\ell}}{\ell!}.
\end{equation*}
The negative branch multiplies this sum by $(-1)^\ell$ and acquires
the bra phase $e^{-i\varphi}$. This factor determines how the two
branches combine in sectors of even and odd total photon number.
Summing the Fock-pair amplitudes within that sector gives, for
$n\ge 2k$,
\begin{equation}
b_n^{(k)}
=\frac{e^{-|\alpha|^2-\beta^2}\beta^{2k}}{\sqrt{\mathbb N_{2,k}}}
 \frac{z^{n-2k}}{(n-2k)!}
 \bigl[1+(-1)^{n-2k}e^{-i\varphi}\bigr],
\label{eq:si_two_mode_total_overlap}
\end{equation}
where $z=2\alpha^*\beta\cos(\theta/2)$ and $\mathbb N_{2,k}$ is the
full MPACS normalization in Eq.~\eqref{eq:si_normalization}. The overlap vanishes for
$n<2k$. The joint probability of count $q$ and a successful final
projection is
\begin{equation}
J_k(q)=\binom{N}{q}
  \left|\sum_n b_n^{(k)} K_n(q)\right|^2 .
\label{eq:si_two_mode_total_joint}
\end{equation}
The signed record eigenvalues enter the sum of amplitudes in
Eq.~\eqref{eq:si_two_mode_total_joint} before taking the squared
modulus. The success probability is $P_{f,k}=\sum_q J_k(q)$, and
the conditional count distribution is $p_{f,k}(q)=J_k(q)/P_{f,k}$
when $P_{f,k}>0$. This distribution gives
\begin{equation}
\langle X\rangle_{f,k}=\sum_q (q/N-1/2)p_{f,k}(q),\qquad
\Delta\langle X\rangle_k=\langle X\rangle_{f,k}-\langle X\rangle_{\mathrm{no}} .
\label{eq:si_two_mode_total_shift}
\end{equation}

As a check on the sum over counts, the binomial theorem and
$\sum_{\mu=\pm1}u_\mu(n)u_\mu(n')=
\cos[\lambda(n-n')/2]$ give the nonselective-channel expression
\begin{equation}
P_{f,k}=\sum_{n,n'} b_n^{(k)} b_{n'}^{(k)*}
 \cos^N\!\left[\frac{\lambda(n-n')}{2}\right].
\label{eq:si_two_mode_total_channel}
\end{equation}

\paragraph{Control with a sector-dephased final measurement.}
To isolate coherence between distinct total-photon-number sectors, we dephase the final measurement effect in the eigenspaces of $\hat A$, preserving coherence within each sector. The resulting joint probability is
\[
J_k^{\mathrm d}(q)=\binom{N}{q}\sum_n |b_n^{(k)}|^2|K_n(q)|^2.
\]
For the parameters of Fig.~6, this control gives mean shifts of $-0.09147$, $+0.01898$, and $+0.11204$ for $k=0,1,2$, respectively. These shifts are independent of $N$ in the dephased model.

\paragraph{Exact conditional moments.}
Write $B_{nn'}=b_n^{(k)}b_{n'}^{(k)*}$ and define the single-cycle sums
\begin{align*}
 C_{nn'}&=\sum_{\mu=\pm1}u_\mu(n)u_\mu(n')
 =\cos\!\left[\frac{\lambda(n-n')}{2}\right],\\
 T_{nn'}&=\sum_{\mu=\pm1}\mu\,u_\mu(n)u_\mu(n')
 =\sin\!\left[\frac{\lambda(n+n')}{2}\right].
\end{align*}
Equation~\eqref{eq:si_two_mode_total_channel} follows by summing over
all ordered records, giving one factor of $C_{nn'}$ per cycle. Since
$X=(2N)^{-1}\sum_{j=1}^N\mu_j$, the first moment replaces one such factor
by $T_{nn'}$. In $X^2$, terms with two distinct cycles give two factors
of $T_{nn'}$, while the $N$ terms with $\mu_j^2=1$ recover the success
probability. Hence,
\begin{align*}
 \langle X\rangle_{f,k}
 &=\frac{1}{2P_{f,k}}\sum_{n,n'}B_{nn'}T_{nn'}C_{nn'}^{N-1},\\
 \langle X^2\rangle_{f,k}
 &=\frac{1}{4N}+\frac{N-1}{4NP_{f,k}}
 \sum_{n,n'}B_{nn'}T_{nn'}^2C_{nn'}^{N-2},\qquad N\ge2.
\end{align*}
The conditional width is
$\sigma_{f,k}=[\langle X^2\rangle_{f,k}-\langle X\rangle_{f,k}^2]^{1/2}$.
The factor $C_{nn'}^N$ describes the accumulated effect of the Ramsey
sequence on coherence between total-number sectors.

\paragraph{Weak-value response.}
With $S=2q-N$, the complete-record operator at fixed $N$ has the expansion
\begin{equation*}
 K(q)=2^{-N/2}\left[I+\frac{\lambda S}{2}\hat A
 +\lambda^2\left(\frac{S^2}{8}-\frac{N}{4}\right)\hat A^2+\cdots\right].
\end{equation*}
For nonzero initial--final overlap, the linear term introduces the weak
value $A_w^{(k)}=\langle\psi_f^{(k)}|\hat A|\psi_i\rangle/
\langle\psi_f^{(k)}|\psi_i\rangle=\sum_n n b_n^{(k)}/\sum_n b_n^{(k)}$.
In Eq.~\eqref{eq:si_two_mode_total_overlap}, the sum over $n$ is
proportional to $F(z)=e^z+e^{-i\varphi}e^{-z}$. The extra factor of
$n=2k+(n-2k)$ in the numerator amounts to applying $2k+z\partial_z$
to $F(z)$. This gives Eq.~(15) of the main text,
\begin{equation*}
 A_w^{(k)}=2k+z\frac{e^z-e^{-i\varphi}e^{-z}}{e^z+e^{-i\varphi}e^{-z}}.
\end{equation*}
At zero coupling, $p_0(q)=2^{-N}\binom{N}{q}$,
$\langle S\rangle_0=0$, and $\langle S^2\rangle_0=N$. To first order,
$p_{f,k}(q)\simeq p_0(q)[1+\lambda S\operatorname{Re}A_w^{(k)}]$.
The linear term sums to zero, so the success probability has no linear
correction. Averaging $X=S/(2N)$ gives
$\langle X\rangle_{f,k}\simeq\lambda\operatorname{Re}A_w^{(k)}/2$,
while Eq.~\eqref{eq:si_two_mode_total_raw_mean} gives
$\langle X\rangle_{\mathrm{no}}\simeq\lambda\beta^2$. Thus
\begin{equation*}
 \Delta\langle X\rangle_k\simeq\frac{\lambda}{2}
 \left[\operatorname{Re}A_w^{(k)}-2\beta^2\right],\qquad
 \sigma_{f,k}\simeq\frac{1}{2\sqrt N}.
\end{equation*}
The leading displacement of $X$ is independent of $N$, while the leading
width decreases as $N^{-1/2}$ within the weak-response regime.
Squaring the expanded amplitude and summing over the fair binomial
ensemble gives the first correction to the success probability,
\begin{equation*}
 \frac{P_{f,k}}{P_{f,k}^{(0)}}=1+\frac{N\lambda^2}{4}
 \left[|A_w^{(k)}|^2-\operatorname{Re}(\hat A^2)_w^{(k)}\right]
 +O(\lambda^4),
\end{equation*}
where $P_{f,k}^{(0)}=|\langle\psi_f^{(k)}|\psi_i\rangle|^2$ and
$(\hat A^2)_w^{(k)}$ is obtained by replacing $\hat A$ with $\hat A^2$
in the weak-value ratio. For typical records with $S=O(\sqrt N)$, the
first two correction terms are controlled by $\sqrt N|\lambda A_w^{(k)}|$
and $N\lambda^2|(\hat A^2)_w^{(k)}|$. Because photon number is unbounded,
higher moments and the populated photon-number tail also enter this
check. When the accumulated corrections become appreciable, the exact
record distribution and finite-sequence moments above apply.

\paragraph{Monte Carlo sampling and benchmarks.}
For Fig.~6 of the main text, we generated $10^4$ Ramsey trajectories with $\beta=3/2$, $\theta=0$, $\alpha=1$, $\varphi=\pi/2$, and $\lambda=\pi/25$ ($g=1$ and $t=\pi/50$ in simulation units).
We truncated the total photon number at $n=32$ and renormalized
the input, for which the discarded Poisson weight is
$5.3\times10^{-18}$. The target retained its full normalization.
At each cycle we sampled $\mu$ with probability
$\|\hat M_\mu|\psi\rangle\|^2$ and normalized the updated cavity
state. We used a NumPy-compatible PCG64 generator with seed $1$.The two panels in Fig.~6 use the $N=50$ and $N=500$ prefixes of the same trajectory ensemble. We also evaluated intermediate checkpoints at $N=100$ and $N=300$. For each $N$ and each choice of $k$, we tested
the corresponding final projection separately. A record with
count $q$ was retained with probability $J_k(q)/p_{\mathrm{no}}(q)$,
equivalently the squared overlap of the final MPACS with the
normalized trajectory state. Sample means and retained fractions
were computed directly from the counts. Gaussian smoothing in
Fig.~6 used standard deviations of one count bin for $N=50$
and $3.5$ bins for $N=500$. Eq.~\eqref{eq:si_two_mode_total_raw_mean} gives an unconditioned mean of $\langle X\rangle_{\mathrm{no}}=0.25797$ at both displayed sequence lengths. For $k=2$, the exact conditional mean shifts are $+0.11936$ at $N=50$ and $+0.11233$ at $N=500$, with success probabilities of $10.784\%$ and $5.428\%$, respectively. The corresponding Monte Carlo shifts are $+0.11885$ and $+0.11245$, obtained from 1,076 and 555 retained trajectories out of $10^4$.